\documentclass[aps,pra,twocolumn,superscriptaddress,floatfix,nofootinbib]{revtex4-2}

\usepackage{amsmath,amssymb,amsthm}
\usepackage{graphicx}
\usepackage{xcolor}
\usepackage{tikz}
\usetikzlibrary{arrows.meta,calc,shapes.symbols}
\usepackage{bm}
\usepackage{mathtools}
\usepackage{booktabs}
\usepackage{placeins}

\definecolor{noiseBlue}{RGB}{60,105,180}
\definecolor{noiseOrange}{RGB}{215,115,45}
\definecolor{noiseRed}{RGB}{180,55,65}
\definecolor{citationBlue}{RGB}{0,75,150}
\definecolor{linkMagenta}{RGB}{160,35,120}

\usepackage[
  colorlinks=true,
  linkcolor=linkMagenta,
  citecolor=citationBlue,
  urlcolor=linkMagenta,
  filecolor=linkMagenta
]{hyperref}

\usepackage[capitalise]{cleveref}
\crefname{section}{Sec.}{Secs.}
\Crefname{section}{Section}{Sections}
\crefname{subsection}{Sec.}{Secs.}
\Crefname{subsection}{Section}{Sections}
\crefname{subsubsection}{Sec.}{Secs.}
\Crefname{subsubsection}{Section}{Sections}
\crefname{figure}{Fig.}{Figs.}
\Crefname{figure}{Figure}{Figures}
\crefname{equation}{Eq.}{Eqs.}
\Crefname{equation}{Equation}{Equations}

\tikzset{
  noise qubit/.style={
    circle,
    draw=black!55,
    fill=white,
    minimum size=4.4mm,
    inner sep=0pt,
    font=\scriptsize
  },
  noise line/.style={draw=black!30, line width=0.35pt},
  noise floor/.style={
    draw=noiseBlue!75!black,
    line width=0.4pt,
    -{Latex[length=1.2mm,width=1.0mm]}
  },
  noise joint/.style={
    draw=noiseOrange!90!black,
    line width=0.9pt,
    line cap=round
  },
  noise faint joint/.style={
    draw=noiseOrange!75!black,
    line width=0.35pt,
    opacity=0.55,
    line cap=round
  },
  noise elevated arrow/.style={
    draw=noiseRed!90!black,
    line width=0.5pt,
    -{Latex[length=1.2mm,width=1.0mm]}
  },
  noise caption/.style={font=\scriptsize, align=center},
  noise tiny/.style={font=\tiny, align=center}
}

\makeatletter
\def\@bibstyle{apsrev4-2-sane}
\def\@bibdataout@aps{%
 \immediate\write\@bibdataout{%
  @CONTROL{%
   apsrev42Control%
   \longbibliography@sw{%
    ,author="48",editor="1",pages="0",title="0",year="1"%
   }{%
    ,author="48",editor="1",pages="0",title="",year="1"%
   }%
  }%
 }%
 \if@filesw
  \immediate\write\@auxout{\string\citation{apsrev42Control}}%
 \fi
}%
\makeatother

\begin{document}

\title{When Two Qubits Fail Together: Quantifying the Logical Cost of Correlation in Quantum Error Correction}

\author{Giacomo Pantaleoni}
\affiliation{School of Physics and Astronomy, Monash University, Clayton, VIC 3800, Australia}
\affiliation{School of Mathematical and Physical Sciences, Macquarie University, Sydney, NSW 2109, Australia}
\author{Remmy Zen}
\affiliation{School of Physics and Astronomy, Monash University, Clayton, VIC 3800, Australia}
\affiliation{School of Mathematical and Physical Sciences, Macquarie University, Sydney, NSW 2109, Australia}
\author{Omprakash Chandra}
\affiliation{School of Mathematical and Physical Sciences, Macquarie University, Sydney, NSW 2109, Australia}
\author{John Fidel Kam}
\affiliation{School of Physics and Astronomy, Monash University, Clayton, VIC 3800, Australia}
\author{Fazeleh Sadat Kazemian}
\affiliation{School of Physics and Astronomy, Monash University, Clayton, VIC 3800, Australia}
\author{Thomas M. Stace}
\affiliation{School of Mathematics and Physics, The University of Queensland, Brisbane, QLD 4072, Australia}
\author{Gavin K. Brennen}
\affiliation{School of Mathematical and Physical Sciences, Macquarie University, Sydney, NSW 2109, Australia}
\author{Kavan Modi}
\affiliation{Science, Mathematics and Technology Cluster, Singapore University of Technology and Design, Singapore 487372}
\affiliation{Centre for Quantum Technologies, National University of Singapore, Singapore 117543}
\affiliation{School of Physics and Astronomy, Monash University, Clayton, VIC 3800, Australia}
\author{Angus Southwell}
\affiliation{School of Physics and Astronomy, Monash University, Clayton, VIC 3800, Australia}

\begin{abstract}
Noise in real quantum devices can lead to correlated errors, in which multiple qubits fail together through crosstalk, leakage, radiation, shared controls, and faulty couplers. Here, we are interested in how to capture the effects of correlations, beyond the simple increase in overall error intensity that correlations produce.  We do this by answering a series of questions to elucidate the degree to which correlations \emph{per se} degrade logical performance of different quantum error-correcting codes, compared to various models of independent noise.  We find that the effects of structured noise on logical performance cannot be captured uniformly across disparate codes using a single simple independent-error model. Instead, the effect of correlated errors is very much dependent on the code itself. This conclusion strongly suggests that a performance advantage can be gained by selecting and optimising codes dependent on hardware-aware models of physical error processes.
\end{abstract}

\maketitle

\section{Introduction}
\label{sec:introduction}

As quantum computers grow larger, noise in these devices will grow increasingly complex and structured, exposing physical qubits to a range of noise processes with different physical origins~\cite{vepsalainen_impact_2020,wilen_correlated_2021,mcewen_removing_2021,miao_overcoming_2023,mcewen_resolving_2022,bratrud_measurement_2025,harper_learning_2023,google_suppressing_2023,google_below_2025}.
Quantum error correction (QEC) provides a scalable pathway to reliable quantum computation in the presence of noise,  using redundancy across many physical qubits to mimic the logical behaviour of a small set of robust logical qubits~\cite{Shor1995SchemeReducingDecoherence,steane_error_1996,dennis_topological_2002,google_suppressing_2023,google_below_2025}.

Despite the complexity of structured quantum noise in real physical systems, QEC codes are often assessed against a simple independent and identically distributed (IID) error model, which is characterised by a single parameter, $p$, quantifying the IID error rate per qubit. This parameter is meant to capture the average intensity of the noise across all qubits.
The logical error rate (LER) of a code --- the rate at which error correction fails to recover the logical qubit --- is then analysed as a function of this idealised error rate $p$.

While simplified IID models are analytically and numerically convenient, in practice, code performance depends on the structure of the underlying noise. This dependence manifests in several ways.
Two noise models with the same simple, code-independent noise statistics can produce markedly different logical error rates, depending on the Pauli bias~\cite{tuckett_tailoring_2019,ataides_xzzx_2021,roffe_biastailored_2023,dua_clifforddeformed_2024} or on the strength of correlations in the noise~\cite{fowler_quantifying_2014,nickerson_analysing_2019,chubb_statistical_2021}.
Moreover, the same noise model can affect codes to different extents and can change which code performs best~\cite{tiurev_correcting_2023,demarti_performance_2022}.
Correlations also arise without a direct physical correlated mechanism: in circuit-level simulations, simple independent faults on ancillas or two-qubit gates can propagate through the extraction circuit to multi-qubit data errors, often called hook errors~\cite{dennis_topological_2002,pacenti_turboannihilation_2025}.
Accordingly, the quantum error correction literature has long identified correlated errors as a potential cause of LER degradation. Analyses of scalable quantum computation and quantum memories showed that long-range, Gaussian, decaying, spatial, and statistical correlations can alter logical error rates and fault-tolerance thresholds~\cite{aharonov_faulttolerant_2006,ng_faulttolerant_2009,preskill_sufficient_2012,klesse_quantum_2005,bagewadi_effect_2025}.
Statistical-mechanical approaches relate correlated Pauli and circuit-level noise models to decoding performance and threshold behaviour~\cite{chubb_statistical_2021,vodola_fundamental_2022}, and surface-code studies examine nearest-neighbour and next-nearest-neighbour correlations, many-qubit events, long-range pairwise faults, diffusive processes, bursts, and rare-region effects as mechanisms that can raise logical failure rates~\cite{wang_exact_2025,wang_symmetry_2025,fowler_quantifying_2014,nickerson_analysing_2019,tan_resilience_2024,sriram_rare_2024}.
This implies a trade-off: while convenient, IID models are too simple for quantifying the error-correcting capability of a code against non-IID (\emph{structured}) noise. However, structured noise adds computational overhead to model parameterisation and decoding, and many efficient decoders rely on the assumption of independent noise.
Trying to accurately model physical noise processes and account for structure such as correlations can rapidly lead to computationally intractable decoding problems.

Given the complex interplay of structured noise, QEC codes, and decoders, hardware developers are left with the short-term practical question of how best to handle structured noise in their experiments. There is also a longer-term opportunity to optimise codes and their implementation in the presence of structured noise. However, noise tomography, noise-aware decoding, and code optimisation are all computationally expensive.
This computational burden raises the question of how much of the logical effect can be explained by simple summary statistics of the noise model. If these statistics suffice, the complexity of structured noise could be omitted when comparing codes, and instead simpler surrogates retaining only the relevant statistics could be used with substantial computational and conceptual savings. 
To this end, we formulate this notion under the following questions, whose answers are amenable to numerical analysis:
\begin{enumerate}
\itemsep0em
\item\label{q:noise-strength} Does structured noise degrade logical performance solely because of the increase in the effective noise strength?
\item\label{q:code-consistency} Is this logical performance degradation consistent across codes?
\item\label{q:simpler-models} If not, can the performance variability be predicted by simpler models?
\end{enumerate}

In this paper, we show that the answer to all of these questions is most likely `no'. Instead, our results show that simpler models and code-independent noise statistics do not consistently explain the logical effects of structured noise. We find that under maximum-likelihood (ML) decoding with full knowledge of the noise model, structured noise affects the LER of different codes substantially differently, even when accounting for some measure of noise strength. Our results highlight that the effects of different types of noise structure on LER are deeply intertwined with each other, as well as the choice of code.

We also show that structured noise complicates code choice: knowledge of the noise structure can guide improvements to the code and its implementation. We demonstrate this by relabelling the qubits of a fixed code and searching over stabilizer codes, with both approaches reducing the LER under a given noise model. These examples show that accurate knowledge of the underlying noise model can be used to improve QEC in different, complementary ways.

To answer the questions posed above, we consider a number of simple parameterised noise models, each designed to exemplify a minimal instance of non-IID structured noise.  We numerically assess the performance of a set of small codes against these different noise models, yielding comparative performance benchmarks.
These noise models are code-capacity models --- i.e., perfect syndrome extraction with no measurement errors or fault propagation. In this setting, we show that the effects of structured noise are strongly code-dependent.
Our results indicate that the interplay between different aspects of noise structure, such as correlations and spatial inhomogeneity (which we call \emph{anisotropy}), leads to complex, code-dependent behaviour of the LER.

We then show that knowledge of correlations and anisotropy can be leveraged to optimise the layout of a given code~\cite{demarti_performance_2022,khosravani_heterogeneous_2026} or search for better, noise-adapted codes~\cite{Rigby2020OptimizingShortStabilizer,webster_engineering_2025,olle_simultaneous_2024,meyer_learning_2026}. Both of these optimisations can lead to significantly improved decoding performance. This is analogous to optimising codes via Clifford deformation in the case of Pauli-biased noise, i.e., differing rates of $X$, $Y$, and $Z$ errors on each qubit~\cite{tuckett_tailoring_2019,ataides_xzzx_2021,roffe_biastailored_2023,tiurev_correcting_2023,dua_clifforddeformed_2024,zen_optimizing_2026}. This highlights that knowledge of different aspects of structured noise can be used to achieve better performance in different, complementary ways across a range of quantum computing architectures.

While our simulations focus on small codes and toy noise models, we suspect their ramifications extend to more realistic noise models, circuit-level simulations, and even near-term experiments. More realistic noise models are likely to be far more complex, and this complexity is likely to make IID models even less accurate proxies for simulation and decoding. These ideas can also be extended to circuit-level simulations via the spacetime code formalism~\cite{delfosse_spacetime_2023}, which reduces decoding of circuit-level noise to the problem of decoding code-capacity noise on a larger stabilizer code. In this framework, space-time correlations in circuit-level noise, which have been shown to be present in quantum devices~\cite{harper_learning_2023,google_suppressing_2023,google_below_2025}, become spatial correlations in the code-capacity noise model acting on the spacetime code. Near-term QEC experiments will likely focus on implementing small codes, and so the effects of structured noise on the small codes we use in our simulations foreshadow the challenges of decoding complex, real-world device noise in these experiments.

The remainder of the paper is organised as follows.
Section~\ref{sec:noise-models} defines the noise models used throughout and describes the \emph{matching rules} with which we compare correlated noise models with independent references while preserving a notion of ``effective noise strength''. In
Sec.~\ref{sec:results} we provide numerical simulations of a handful of codes against these noise models, with selected codes displayed in the main text and extra results reported in \cref{app:extended-codes}. In \cref{sec:interpretation}, we interpret the results in the context of the aforementioned questions and explore how codes and complex noise jointly determine the logical error rate. In
Sec.~\ref{sec:code-choice} we show how knowledge of noise complexities can be leveraged with two examples: relabelling fixed codes under a fixed non-IID distribution, and searching stabilizer codes with ML logical error rate as the objective.
Section~\ref{sec:conclusion} concludes.

\section{Background: Decoding, Noise Models, and Matching Rules}
\label{sec:noise-models}
\noindent

In this section, we briefly review maximum-likelihood decoding, the Pauli noise models we study, and our methods for comparing different noise models via what we call matching rules. Along the way, we explain how these choices help us address the questions posed in the introduction.

\subsection{Maximum-Likelihood Decoding}

We estimate the LER under ML decoding for three reasons. Firstly, ML provides a common decoding rule across our heterogeneous code set. This removes any bias that could come from the different types of decoders available for each code. Secondly, it uses the full probability distribution, including correlations and anisotropy that practical decoders may discard. ML decoding thus allows us to disentangle the effects of structured noise from the limitations of more noise-ignorant decoders. Thirdly, it gives the lowest LER attainable for each code and noise model. The remaining differences in LER therefore reflect how each code responds to each noise model. Its computational cost restricts our analysis to small codes.

For each syndrome, the ML decoder adds the probabilities of all physical errors in each logical coset and chooses the coset with the largest total probability.
Our numerical implementation estimates the LER from a finite subset of physical errors, with the omitted probability providing a deterministic bound on the truncation error.
All LER values used to construct the figures satisfy a \(2\%\) relative-error criterion under this bound, except the unconstrained \([[19,1]]\) code searches, for which we report the bound itself.
Appendix~\ref{app:ml-decoding} outlines the calculation, derives the truncation bound, and adapts it to the correlated probability distributions used here~\cite{Rigby2020OptimizingShortStabilizer}.
Consequently, the code and physical probability distribution determine differences among the reported LERs under a common optimal decoder.

\subsection{Pauli Channels and Noise Structure}
\label{sec:noise-construction}
\noindent

Here we give the fundamental definitions and common notation that we use to discuss our noise models throughout this paper. We study code-capacity noise models, where Pauli errors act directly on the data qubits, syndrome extraction is error-free, and each noise model is represented by a probability distribution \(P(E)\) over Pauli outcomes \(E\).

Let $\overline{\mathcal{P}}_n := \{I,X,Y,Z\}^{\otimes n}$ denote the phaseless $n$-qubit Pauli group, obtained by identifying Pauli operators that differ only by a global phase.\footnote{This identification is natural because $(\omega E)\rho(\omega E)^\dagger = E\rho E^\dagger$ for $|\omega|=1$, so such operators define the same physical noise process.}
For each $E\in\overline{\mathcal{P}}_n$, the corresponding Pauli operation is
\begin{gather}
\mathcal{S}_E(\rho)=E\rho E^\dagger,
\end{gather}
where $\rho \in \mathcal{B}(\mathcal{H}_n)$ is a density matrix acting on the $n$-qubit Hilbert space $\mathcal{H}_n = \mathbb{C}^{2^n}$.
A classical Pauli channel is a convex combination of these operations,
\begin{gather}
\begin{split}
& \mathcal{N}(\rho) = \sum_{E \in \overline{\mathcal{P}}_n} P(E) \, \mathcal{S}_E(\rho), \\
\mbox{with} \quad & P(E) \ge 0 \quad \mbox{and} \quad \sum_E P(E) = 1.
\end{split}
\end{gather}
In what follows, the undecorated symbols \(\mathcal N\) and \(P\) denote a generic Pauli channel and its probability distribution.
We distinguish the model families studied here by subscripts, writing \(\mathcal N_M\) and \(P_M\) for model \(M\).
If \(\theta\) denotes the parameters of that family, then \(\mathcal N_M(\theta)\) denotes the channel and \(P_M(E;\theta)\) the probability assigned to the Pauli outcome \(E\).
We suppress the number of qubits \(n\) from these arguments because this is fixed by the code in each calculation.

Denote a Pauli string with \(E=E_0\otimes\cdots\otimes E_{n-1}\in\overline{\mathcal P}_n\), with \(E_i\in\{I,X,Y,Z\}\) its restriction to qubit \(i\).
We call a Pauli channel \emph{uncorrelated}, or \emph{independent}, if the single-qubit Pauli errors are mutually independent, that is, if
\begin{equation}
\label{eq:factorization_condition}
  P(E)=\prod_{i=0}^{n-1} P_i(E_i)
\end{equation}
for every \(E\), where \(P_i\) is the marginal distribution on qubit \(i\).
We call the channel \emph{correlated} otherwise. We call a model \emph{isotropic} if the marginal probabilities of errors on each qubit are identical, otherwise it is \emph{anisotropic}.

Pauli channels are closed under composition, that is, if $\mathcal{N}_P$ and $\mathcal{N}_Q$ correspond to distributions $P$ and $Q$, then $\mathcal{N}_P\circ\mathcal{N}_Q$ is again a Pauli channel.
The composition law between two distributions is their discrete convolution,
\begin{equation}
(Q * P)(K) = \sum_{EF = K} Q(F) \, P(E),
\end{equation}
where \(E F\) is understood above as the composition law in $\overline{\mathcal{P}}_n$.

\subsection{Structured Noise Model Families}

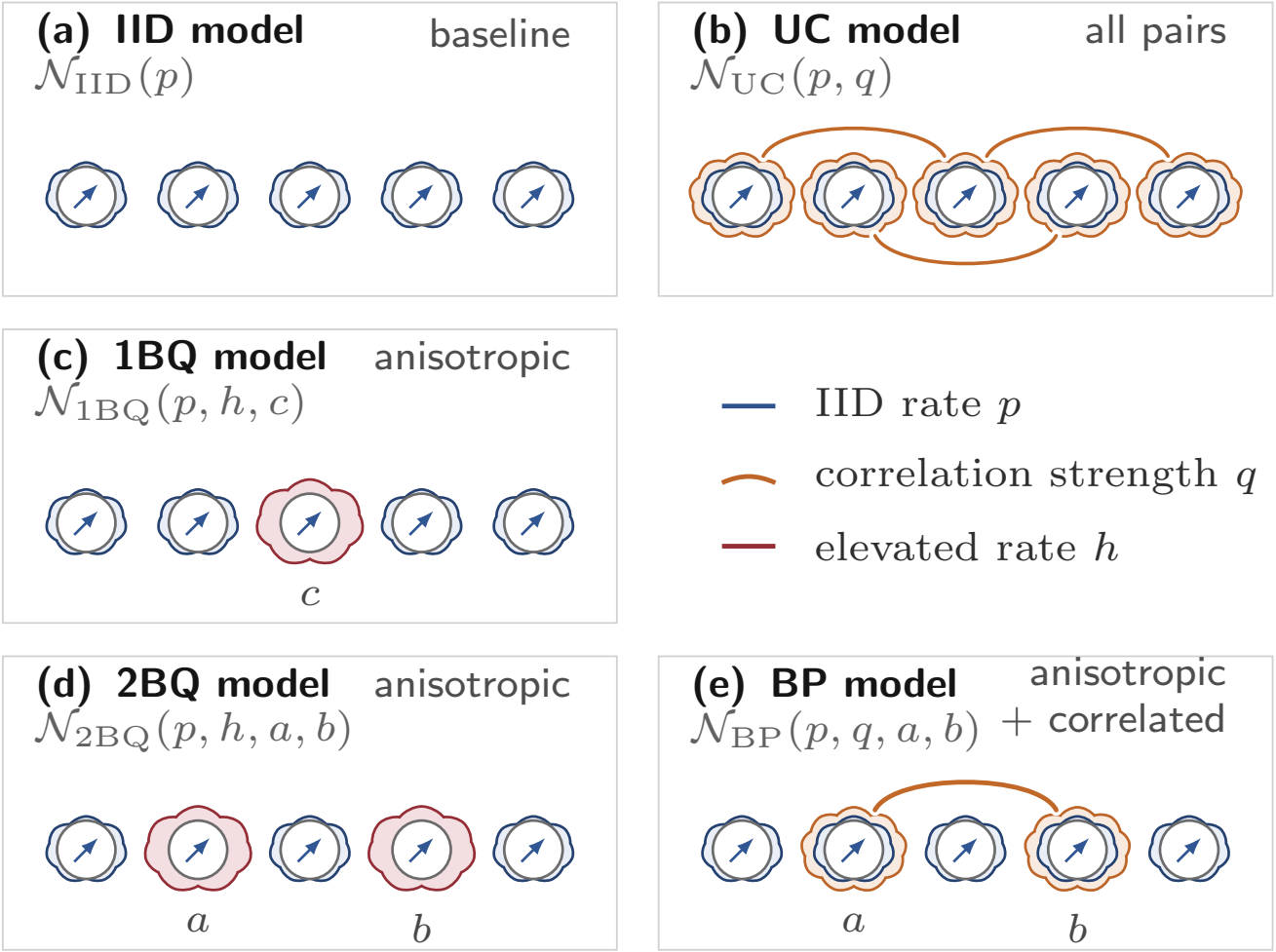
\begin{figure}[t]
\centering
\resizebox{\columnwidth}{!}{%
\begin{tikzpicture}[x=1cm,y=1cm]
  \tikzset{
    structural stroke/.style={line width=0.30pt},
    object stroke/.style={line width=0.45pt},
    emphasis stroke/.style={line width=0.80pt},
    panel frame/.style={structural stroke, draw=black!18},
    panel heading/.style={
      font=\sffamily\bfseries\scriptsize,
      anchor=west,
      text=black!92
    },
    panel formula/.style={
      font=\scriptsize,
      anchor=west,
      text=black!62
    },
    descriptor/.style={
      font=\sffamily\scriptsize,
      anchor=east,
      text=black!70
    },
    site marker/.style={font=\scriptsize, anchor=north, text=black!72},
    legend text/.style={font=\scriptsize, anchor=west, text=black!82},
    legend local mark/.style={emphasis stroke, draw=noiseBlue!78!black},
    legend correlated mark/.style={emphasis stroke, draw=noiseOrange!88!black},
    legend elevated mark/.style={emphasis stroke, draw=noiseRed!82!black},
    noise qubit/.style={
      circle,
      object stroke,
      draw=black!58,
      fill=white,
      minimum size=3.5mm,
      inner sep=0pt,
      font=\tiny
    },
    noise cloud/.style={
      cloud,
      cloud puffs=7,
      cloud puff arc=105,
      aspect=1.25,
      draw=noiseBlue!62!black,
      fill=noiseBlue!11,
      object stroke,
      minimum width=4.8mm,
      minimum height=4.0mm,
      inner sep=0pt
    },
    noise elevated cloud/.style={
      noise cloud,
      object stroke,
      draw=noiseRed!82!black,
      fill=noiseRed!16,
      minimum width=6.4mm,
      minimum height=5.2mm
    },
    noise correlated cloud/.style={
      cloud,
      cloud puffs=9,
      cloud puff arc=105,
      aspect=1.25,
      draw=noiseOrange!88!black,
      fill=noiseOrange!15,
      object stroke,
      minimum width=6.3mm,
      minimum height=5.1mm,
      inner sep=0pt
    },
    spin arrow/.style={
      object stroke,
      draw=noiseBlue!82!black,
      -{Latex[length=1.05mm,width=0.78mm]}
    },
    correlation arc/.style={
      emphasis stroke,
      draw=noiseOrange!90!black,
      line cap=round,
      shorten >=2.7mm,
      shorten <=2.7mm
    },
    correlation arc light/.style={
      correlation arc,
      line width=0.60pt
    },
    correlation halo/.style={
      draw=white,
      line width=2.0pt,
      line cap=round,
      shorten >=2.7mm,
      shorten <=2.7mm
    }
  }

  \def\panelW{3.68}
  \def\panelH{1.76}
  \def\xgap{3.93}
  \def\ygap{1.96}
  \def\headingX{0.08}
  \def\headingY{1.58}
  \def\formulaY{1.31}
  \def\siteX{0.50}
  \def\siteStep{0.67}
  \def\siteY{0.60}

  \def\SiteCoordinates#1{%
    \foreach \i in {0,...,4} {
      \coordinate (#1\i) at ({\siteX+\siteStep*\i},\siteY);
    }%
  }
  \def\SpinAt#1{%
    \node[noise qubit] at (#1) {};
    \draw[spin arrow]
      ($(#1)+(-0.72mm,-0.72mm)$) -- ($(#1)+(0.72mm,0.72mm)$);
  }
  \def\BlueSite#1{%
    \node[noise cloud] at (#1) {};
    \SpinAt{#1}%
  }
  \def\RedSite#1{%
    \node[noise elevated cloud] at (#1) {};
    \SpinAt{#1}%
  }
  \def\CorrelatedSite#1{%
    \node[noise correlated cloud] at (#1) {};
    \node[noise cloud] at (#1) {};
    \SpinAt{#1}%
  }
  \def\CorrelationArc#1#2#3#4{%
    \draw[correlation halo] (#2) to[bend left=#4] (#3);
    \draw[#1] (#2) to[bend left=#4] (#3);
  }

  \begin{scope}[shift={(\xgap,\ygap)}]
    \draw[legend local mark] (0.38,1.30) -- (0.70,1.30);
    \node[legend text] at (0.82,1.30) {IID rate \(p\)};
    \draw[legend correlated mark] (0.38,0.84) to[bend left=24] (0.70,0.84);
    \node[legend text] at (0.82,0.88) {correlation strength \(q\)};
    \draw[legend elevated mark] (0.38,0.46) -- (0.70,0.46);
    \node[legend text] at (0.82,0.46) {elevated rate \(h\)};
  \end{scope}

  \begin{scope}[shift={(0,2*\ygap)}]
    \draw[panel frame] (0,0) rectangle (\panelW,\panelH);
    \node[panel heading] at (\headingX,\headingY) {(a)\enspace IID model};
    \node[panel formula] at (\headingX,\formulaY)
      {$\mathcal{N}_{\mathrm{IID}}(p)$};
    \node[descriptor] at (3.52,\headingY) {baseline};
    \SiteCoordinates{a}
    \foreach \i in {0,...,4} {
      \BlueSite{a\i}
    }
  \end{scope}

  \begin{scope}[shift={(\xgap,2*\ygap)}]
    \draw[panel frame] (0,0) rectangle (\panelW,\panelH);
    \node[panel heading] at (\headingX,\headingY)
      {(b)\enspace UC model};
    \node[panel formula] at (\headingX,\formulaY)
      {$\mathcal{N}_{\mathrm{UC}}(p,q)$};
    \node[descriptor] at (3.52,\headingY) {all pairs};
    \SiteCoordinates{c}
    \foreach \i in {0,...,4} {
      \CorrelatedSite{c\i}
    }
    \foreach \a/\b/\bend in {
      0/2/62,2/4/62,1/3/-62
    } {
      \CorrelationArc{correlation arc light}{c\a}{c\b}{\bend}
    }
  \end{scope}

  \begin{scope}[shift={(0,\ygap)}]
    \draw[panel frame] (0,0) rectangle (\panelW,\panelH);
    \node[panel heading] at (\headingX,\headingY)
      {(c)\enspace 1BQ model};
    \node[panel formula] at (\headingX,\formulaY)
      {$\mathcal{N}_{\mathrm{1BQ}}(p,h,c)$};
    \node[descriptor] at (3.52,\headingY) {anisotropic};
    \SiteCoordinates{g}
    \foreach \i in {0,1,3,4} {
      \BlueSite{g\i}
    }
    \RedSite{g2}
    \node[site marker] at ($(g2)+(0,-2.7mm)$) {$c$};
  \end{scope}

  \begin{scope}[shift={(0,0)}]
    \draw[panel frame] (0,0) rectangle (\panelW,\panelH);
    \node[panel heading] at (\headingX,\headingY)
      {(d)\enspace 2BQ model};
    \node[panel formula] at (\headingX,\formulaY)
      {$\mathcal{N}_{\mathrm{2BQ}}(p,h,a,b)$};
    \node[descriptor] at (3.52,\headingY) {anisotropic};
    \SiteCoordinates{d}
    \foreach \i in {0,2,4} {
      \BlueSite{d\i}
    }
    \RedSite{d1}
    \RedSite{d3}
    \node[site marker] at ($(d1)+(0,-2.7mm)$) {$a$};
    \node[site marker] at ($(d3)+(0,-2.7mm)$) {$b$};
  \end{scope}

  \begin{scope}[shift={(\xgap,0)}]
    \draw[panel frame] (0,0) rectangle (\panelW,\panelH);
    \node[panel heading] at (\headingX,\headingY)
      {(e)\enspace BP model};
    \node[panel formula] at (\headingX,\formulaY)
      {$\mathcal{N}_{\mathrm{BP}}(p,q,a,b)$};
    \node[descriptor, align=right] at (3.52,\headingY-0.06) {anisotropic\\+ correlated};
    \SiteCoordinates{e}
    \foreach \i in {0,2,4} {
      \BlueSite{e\i}
    }
    \CorrelatedSite{e1}
    \CorrelatedSite{e3}
    \CorrelationArc{correlation arc}{e1}{e3}{62}
    \node[site marker] at ($(e1)+(0,-2.7mm)$) {$a$};
    \node[site marker] at ($(e3)+(0,-2.7mm)$) {$b$};
  \end{scope}
\end{tikzpicture}%
}
\caption{Five noise models used in the comparisons. The left column shows the independent models: the IID reference, the 1BQ model with elevated-noise qubit \(c\), and the 2BQ model with elevated-noise qubits \(a\) and \(b\). The right column shows the correlated models: the UC model and the BP model on the selected pair \((a,b)\). Equal blue clouds mark the IID one-qubit noise at the IID rate \(p\). Larger red clouds mark the elevated rate \(h\), while outer orange clouds and orange arcs mark an additional correlated two-qubit channel with correlation strength \(q\). Panel (b) draws only some of the pairwise arcs of the UC model. Arrows on the qubits represent spins. Each panel states the relevant characteristic of the noise model.}
\label{fig:noise_model_cartoons}
\end{figure}

The noise models we use in this paper are simple compositions of two building blocks, a one-qubit depolarising channel and a correlated two-qubit channel, which we define below. We define two correlated models, each of which is a ``minimal'' example of a correlated noise model, and three independent models, which form the reference distributions against which we compare the correlated noise models. \Cref{fig:noise_model_cartoons} graphically describes the models.

We give the exact definitions of these building blocks here, starting with the depolarising channel. As is standard, we define the one-qubit depolarising channel with error probability $p$ acting on qubit $i \in \{0, \dots, n-1\}$ by
\begin{equation}\label{eq:one-qubit-channel}
  \mathcal{D}_i(p) = (1-p)\,\mathcal{I} + \frac{p}{3}\bigl(\mathcal{S}_{X_i}+\mathcal{S}_{Y_i}+\mathcal{S}_{Z_i}\bigr),
\end{equation}
where \(p\) is the total single-qubit error probability.
On the correlated side, the two-qubit channel we use to create correlated error distributions is the channel
\begin{equation}\label{eq:two-qubit-channel}
  \mathcal{C}_{ij}(q_{ij})
  = (1-q_{ij})\,\mathcal{I}
  + \frac{q_{ij}}{9} \sum_{R,S\in\{X,Y,Z\}} \mathcal{S}_{R_i S_j}
\end{equation}
acting on qubits $i$ and $j$.
For \(0<q_{ij}<1\), the two-qubit channel is correlated by construction. It gives each participating qubit a nonzero marginal error probability, but it never produces an error on only one of the two qubits, and thus its distribution does not factorise over these qubits. We use these building blocks to construct all of the noise models we consider in this paper. Since both of these channels are symmetric in $X$, $Y$, and $Z$, none of our noise models have any Pauli bias. This keeps the focus of our work on the effects of correlations and anisotropy.

Now we describe the five noise models we use in the simulations. \Cref{sec:explicit-models} gives their formal definitions. The simplest is the \emph{IID model} (\cref{sec:iid-baseline}), where a single-qubit depolarising channel with the same error probability $p$, which we call the IID rate, is applied to each qubit $i \in \{0, \dots, n-1\}$. The other two independent noise models are the \emph{one-bad-qubit model} (1BQ, \cref{sec:one-bad-qubit-model}), in which one particular qubit's channel has a different rate $h$, which we call the elevated rate because $h>p$ in all but one of the comparisons below, and the \emph{two-bad-qubit model} (2BQ, \cref{sec:two-bad-qubit-model}), which sets the rate of two different qubits to $h$. We set the elevated rate $h$ differently for each simulation to compare independent and correlated distributions in a more structured way. These toy models allow us to study the effects of anisotropic noise on logical error rates in the absence of any other complexities such as correlation.

The two correlated models we study are the \emph{uniform correlated model} (UC, \cref{sec:uniform-corr}) and the \emph{bad-pair model} (BP, \cref{sec:bad-pair-model}), which represent two natural extensions of IID noise: adding pairwise correlations either uniformly across all qubit pairs or locally on a single pair.
The UC model is formed by applying the two-qubit channel in \cref{eq:two-qubit-channel} to each pair of qubits, all with the same probability $q$, and composing this with the IID model defined earlier.
On the other hand, the BP model is formed by applying the two-qubit channel to a single pair, which we call the selected pair, and then composing this with the IID model.
In both correlated models, \(q\) is the probability of each two-qubit channel \(\mathcal C_{ij}(q)\), which we call the correlation strength.
The IID noise in each of these models forms a ``baseline'' that represents the omnipresent background noise in QEC experiments. Meanwhile, the correlated components of these models are minimal in two different ways. The UC model only has pairwise correlations and is symmetric in all qubits, but as a consequence has correlations between all pairs of qubits. This allows us to study the effects of correlations in the absence of anisotropy. On the other hand, the BP model is anisotropic, but it has far fewer correlated pairs of qubits. This model, particularly in comparison to the 2BQ model, allows us to study the interplay between correlation and anisotropy on quantum codes.

While these models are simple, their emergent effects on quantum codes show that the effects of structured noise on quantum codes are unpredictable, code-dependent, qubit-dependent, and potentially deleterious to QEC experiments. These correlated noise models provide interpretable exemplars of the more complex correlations that are known to be present in real quantum devices~\cite{white_unifying_2025}.

\subsection{Comparing Noise Models via Matching Rules}
\label{sec:matching_rules}
\noindent

The main goal of this paper is to determine the extent to which logical error rates are sensitive to the detailed structure of the noise, rather than only to its effective strength. This immediately raises the question of what ``effective noise strength'' means for a correlated error model, since there is no canonical definition. We address this ambiguity by comparing noise models that agree on a chosen statistic of the noise. We refer to the procedure of fixing such a statistic across different noise models as imposing a \emph{matching rule}. Since no single statistic provides a uniquely privileged notion of effective noise strength, we consider several different matching rules, chosen on the basis of physical intuition and the aspects of the noise they are intended to capture. In this section, we define these matching rules and introduce the corresponding notation.

A matching rule is a map that takes two probability distributions, a target and a reference, to two distributions that are ``matched according to one statistic'', meaning that the chosen statistic takes the same value on both distributions. The rules we set in this paper only change a single parameter of one of the two distributions, while keeping the others fixed, so that matching, in this work, amounts to solving one equation for one unknown.

The identity-probability rule is the one we use the most. It equates the probability that no qubit suffers an error, and therefore provides a rough measure of the effective noise strength. For a target model \(T\) with parameters \(\theta_T\) and a reference model \(R\) with parameters \(\theta_R\), we say that the noise models are matched according to the identity-probability rule if they satisfy
\begin{equation}\label{eqn:id-matching-rule}
  P_T(I^{\otimes n};\theta_T)=P_R(I^{\otimes n};\theta_R).
\end{equation}
We use the identity-probability rule as our main comparison because the identity probability is an intuitive measure of effective noise strength. However, it naturally ignores certain details: it does not account for the Pauli weight of these errors, which is often deeply relevant to how correctable they are.

The other three rules are obtained in the same way from different statistics (see \cref{eq:match-expected-weight,eq:match-selected-pair}), each of which retains information that the identity probability discards. To account for the Pauli weight, the expected-Pauli-weight rule equates the expected Pauli weight \(\langle w\rangle_M\), the mean number of qubits on which the Pauli outcome is non-identity, where \(\langle\cdot\rangle_M\) denotes the expectation over Pauli outcomes drawn from \(P_M\). This allows us to compare models on a more equal footing from that perspective. Finally, the selected-pair weight-one and weight-two marginal rules equate the probability that exactly one or both qubits of the selected pair \((a,b)\) are non-identity, after marginalising over the remaining qubits. Matching these probabilities allows for cleaner comparisons of anisotropic models like the BP and 2BQ models, so that we can study the intertwined effects of correlations and anisotropy in structured noise.

We use this framework to determine how much of the damage from structured noise comes from different mechanisms that each affect the effective noise strength of a noise model. There is no single universal definition of effective noise strength: some noise models might have rare events with high Pauli weight, while others might have consistent, lower-weight errors. Comparing the LERs of models matched under different rules gives us a way of empirically studying which properties of these distributions are most deleterious to QEC. For example, if correlations are bad simply because they cause more errors, then a correlated model and an independent model with the same identity probability should have similar logical error rates. On the other hand, if the higher weight of the correlated errors is the bigger problem, then comparing to an independent noise model with the same expected Pauli weight should lead to more similar LER performance.

\section{Logical Performance Under Structured Noise}
\label{sec:results}
\label{sec:characterization_results}

In this section, we perform numerical experiments using the noise models and matching rules defined in Sec.~\ref{sec:noise-models}. Section~\ref{sec:interpretation} interprets the results and relates them to the questions posed in the introduction.

We organise the numerical simulations into five experiments, each of which addresses a question left open by the previous one. Experiment 1 compares the UC model with IID references under two matching rules, which tests question~\ref{q:noise-strength} for correlations in the absence of anisotropy. Experiment 2 does the same for anisotropy in the absence of correlations by moving the elevated-noise qubit of the 1BQ model over every location, and Experiment 3 moves the selected pair of the BP model over every location, so that both also bear on question~\ref{q:code-consistency}. Because the 1BQ and BP models differ both in correlation and in the number of affected qubits, Experiment 4 compares each BP distribution with a 2BQ reference on the same two qubits under the identity-probability rule. Finally, Experiment 5 varies the correlation strength and the matching rule used to construct the 2BQ reference, which tests question~\ref{q:simpler-models}.

We perform these experiments on a set of small codes under code-capacity Pauli noise and maximum-likelihood decoding. Since the decoder is fixed throughout, changes in LER describe how each code responds to the physical error distribution without introducing decoder choice as another source of variation. For the main figures, we choose six codes from various families and varying distances, writing \([[n,k,d]]\) for a code with \(n\) physical qubits, \(k\) logical qubits, and distance \(d\). Among the distance-3 codes, we study the $[[9,1,3]]$ rotated surface code, the $[[9,1,3]]$ Shor code, and the $[[12,2,3]]$ bivariate-bicycle (BB) code as a representative of quantum low-density parity-check codes. We also study the distance-4 $[[16,2,4]]$ rotated toric code and two distance-5 colour codes: the $[[17,1,5]]$ 4.8.8 colour code and the $[[19,1,5]]$ 6.6.6 colour code. The code constructions are defined in Appendix~\ref{app:code-set}. \Cref{app:extended-codes} reports the corresponding experiments for an extended code set.

\subsection{Experiment 1: Isotropically Distributed Correlated Two-Qubit Errors Degrade LER}
\begin{figure*}[t]
  \centering
  \includegraphics[width=\textwidth]{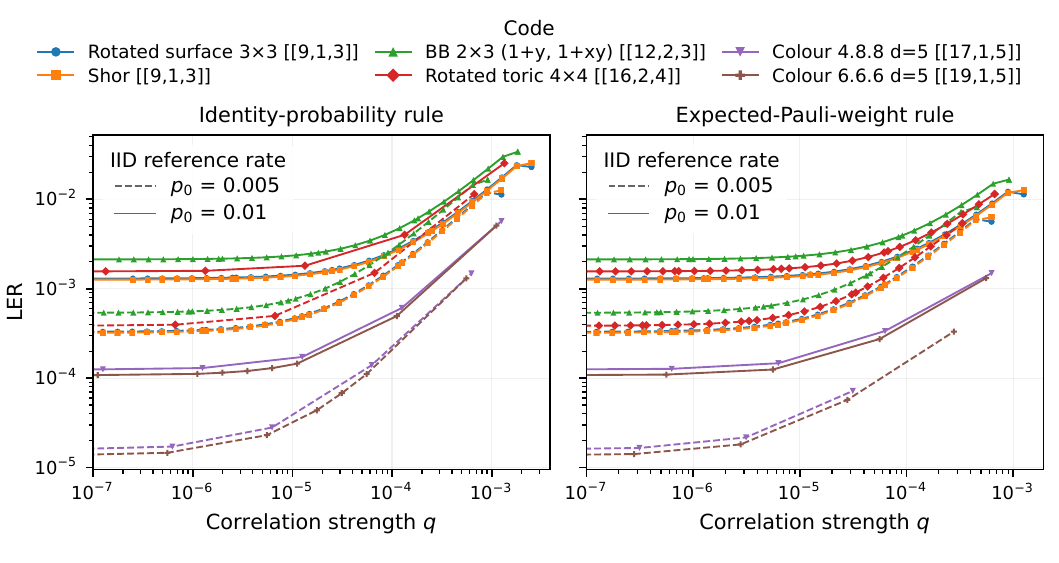}
  \caption{Experiment 1 result: UC model under the identity-probability rule (left panel) and expected-Pauli-weight rule (right panel). The shared vertical axis gives the maximum-likelihood LER, and the horizontal axes give the correlation strength \(q\). Dashed and solid curves use IID reference rates \(p_0=5\times10^{-3}\) and \(p_0=10^{-2}\), respectively. The plateau of each curve at small \(q\) equals the LER of its IID reference. Equation~\eqref{eq:uniform-identity-match-results} determines \(p(q)\) in the left panel, while Eqs.~\eqref{eq:uniform-expected-weight-match-results} and \eqref{eq:uniform-expected-weight-solution} determine \(p(q)\) in the right panel. Every pair of qubits receives the same value of \(q\). In the right panel, the \(4.8.8\) colour-code curve for \(p_0=5\times10^{-3}\) ends at \(q\approx3.1\times10^{-5}\), before its \(p=0\) endpoint at \(q\approx3.1\times10^{-4}\). All plotted LER values satisfy the \(2\%\) relative-error criterion described in Appendix~\ref{app:ml-decoding}. All subsequent plots use the same numerical precision, except Fig.~\ref{fig:stabilizer_code_search_ler_trajectories}, whose caption states its bound.}
  \label{fig:uniform_correlations_matching_rules}
\end{figure*}
\label{sec:results:uniform}

Experiment 1 addresses question~\ref{q:noise-strength} of the introduction for correlated noise without anisotropy. It examines the extent to which an increase in the effective noise strength accounts for the negative effects of one type of noise structure, namely correlations, on logical error rates.
To isolate the effect of correlations from anisotropy, we use the UC model (\cref{sec:uniform-corr}), which is totally symmetric.
We simulate the effects of this noise model on a range of codes at a range of different correlation strengths, including the IID model, which corresponds to a correlation strength of zero.
To control for the effective noise strength, we use two matching rules across two separate simulations: the identity-probability rule and the expected-Pauli-weight rule.

For the left panel of Fig.~\ref{fig:uniform_correlations_matching_rules}, we use IID reference rates \(p_0=5\times10^{-3}\) and \(p_0=10^{-2}\).
For each fixed reference rate, we choose a value of the correlation strength \(q\) and solve one equation for the IID rate \(p\) using the identity-probability rule.
The equation that enforces that the UC distribution and the IID reference have the same identity probability is, in the language of \cref{eqn:id-matching-rule},
\begin{equation}
  \begin{split}
    P_{\mathrm{UC}}(I^{\otimes n};p(q),q)
    &=
    P_{\mathrm{UC}}(I^{\otimes n};p_0,0)\\
    &=
    P_{\mathrm{IID}}(I^{\otimes n};p_0).
  \end{split}
  \label{eq:uniform-identity-match-results}
\end{equation}
Setting \(q=0\) removes every two-qubit channel, so the IID reference in Experiment 1 is the \(q=0\) member of the UC family and has the same identity probability as the IID distribution.
At each value of \(q\), Eq.~\eqref{eq:uniform-identity-match-results} has one unknown, \(p\), and its physical solution \(p(q)\), which also depends on \(p_0\), defines the corresponding point on the plot. All points on a given curve therefore correspond to distributions with the same identity probability.
As \(q\) increases, \(p\) decreases to preserve the probability of a non-identity outcome, while the correlated distribution assigns more probability to higher-weight errors than its IID reference.
Each curve stops when the solution reaches \(p=0\), because larger values of \(q\) would require an unphysical negative IID rate.

Although the absolute LER and its sensitivity to \(q\) vary among the codes, every curve in the left panel of Fig.~\ref{fig:uniform_correlations_matching_rules} rises with the correlation strength up to its last point, for both reference rates.
Under the identity-probability rule, uniformly distributed two-qubit correlated errors therefore increase LER for every displayed code, as well as every code of the extended set (Appendix~\ref{app:extended-codes}, \cref{fig:ext_uniform}), by at least a factor of \(10\) between \(q=0\) and the end of each curve. At the last point of each curve \(p\) reaches \(0\), so the distribution contains only two-qubit channels, and the LER of some codes falls there by up to \(20\%\).
The extended identity-probability calculations show the same overall increase, although the absolute change and the length of the physical \(q\) range depend on the code.

Because identity probability alone does not describe how many qubits are affected by a typical error, we repeat the comparison under the expected-Pauli-weight rule.
The second comparison applies the same procedure with a different constraint.
For each value of \(q\), we solve for \(p\) so that the UC distribution and its IID reference have the same expected Pauli weight, \(np_0\).
For these models, the expectation values are
\begin{align}
  \left\langle w\right\rangle_{\mathrm{UC}}(p,q)
  &=
  \frac{3n}{4}
  \left[
    1-
    \left(1-\frac{4p}{3}\right)
    \left(1-\frac{4q}{3}\right)^{n-1}
  \right],
  \label{eq:uniform-expected-weight}\\
  \left\langle w\right\rangle_{\mathrm{IID}}(p_0)
  &=np_0,
\end{align}
and the expected-Pauli-weight rule
\begin{equation}
  \left\langle w\right\rangle_{\mathrm{UC}}(p(q),q)
  =
  \left\langle w\right\rangle_{\mathrm{UC}}(p_0,0)
  =
  \left\langle w\right\rangle_{\mathrm{IID}}(p_0)
  \label{eq:uniform-expected-weight-match-results}
\end{equation}
determines the IID rate of the correlated distribution:
\begin{equation}
  p(q)=
  \frac{3}{4}
  \left[
    1-
    \frac{1-\frac{4p_0}{3}}
         {\left(1-\frac{4q}{3}\right)^{n-1}}
  \right].
  \label{eq:uniform-expected-weight-solution}
\end{equation}

Under the identity-probability rule, increasing \(q\) leaves the total probability of a non-identity outcome fixed but shifts probability from lower-weight to higher-weight Pauli errors.
Because errors acting on more qubits are generally harder for a fixed code to correct, this redistribution of probability to higher-weight errors is the natural candidate mechanism for the behaviour seen in the left panel of Fig.~\ref{fig:uniform_correlations_matching_rules}.
If it were the whole mechanism, the dependence of the LER on \(q\) would look qualitatively different when the expected Pauli weight is held fixed instead.

However, the right panel of Fig.~\ref{fig:uniform_correlations_matching_rules} shows that, along curves satisfying \(\langle w\rangle_{\mathrm{UC}}=np_0\), the LER of every displayed code increases in a pattern almost identical to that of the left panel, apart from a fall of about \(7\%\) at the final point of the rotated surface code.
For every sampled \(q>0\), the correlated distribution and its IID reference have the same expected Pauli weight but produce different LERs.
Together, these matched comparisons show that the LER response to correlated errors depends on more than the identity probability or expected Pauli weight.

\subsection{Experiment 2: LER Depends on the Location of Independent Noise}
\label{sec:results:one-bad-qubit}

Experiment 2 addresses questions~\ref{q:noise-strength} and~\ref{q:code-consistency} of the introduction for anisotropic noise without correlations, and thereby complements Experiment 1. The 1BQ model (\cref{sec:one-bad-qubit-model}) is the simplest model for studying anisotropy while controlling for the effective noise strength: the elevated-noise qubit \(c\) has the elevated rate \(h\), while the remaining qubits retain the IID rate \(p\) and the complete distribution remains uncorrelated.
Holding \(p\) and \(h\) fixed and varying \(c\) over all qubits therefore measures how strongly logical performance depends on where independent noise is concentrated. If different locations for the elevated-noise qubit lead to different LERs, this shows that anisotropy affects logical error rates in a way beyond simply increasing the effective noise strength.

We plot the relative deviation of each location-specific LER from the mean over all locations for that code.
Normalising by the mean for that code places codes with different absolute LERs on a common relative scale, so the variation across locations measures this sensitivity directly.

Experiment 2 also serves as the baseline for Experiment 3, so we choose \(h\) to give the 1BQ distribution the same identity probability as the BP distribution used there, with \(p=10^{-3}\) and \(q=2\times10^{-2}\).
The required rate \(h\) solves
\begin{equation}
  P_{\mathrm{1BQ}}(I^{\otimes n};p,h,c)
  =
  P_{\mathrm{BP}}(I^{\otimes n};p,q,a,b),
  \label{eq:one-bad-qubit-identity-match}
\end{equation}
which holds for every elevated-noise-qubit location \(c\) and every selected-pair location \((a,b)\).
Using \cref{eq:one-bad-qubit-total-error,eq:bad-pair-total-error} of Appendix~\ref{app:marginals}, \cref{eq:one-bad-qubit-identity-match} reduces to
\begin{equation}
  (1-h)(1-p)
  =
  (1-q)(1-p)^2+q\left(\frac{p}{3}\right)^2,
\end{equation}
and gives \(h\approx2.1\times10^{-2}\).
With this choice, every location in both experiments has the same probability of a non-identity outcome.
The variation in LER across locations can therefore be compared between the two models, indicating whether each code is more sensitive to the location of independent single-qubit noise or to the location of a correlated two-qubit error.

\begin{figure*}[t]
  \centering
  \includegraphics[width=\textwidth]{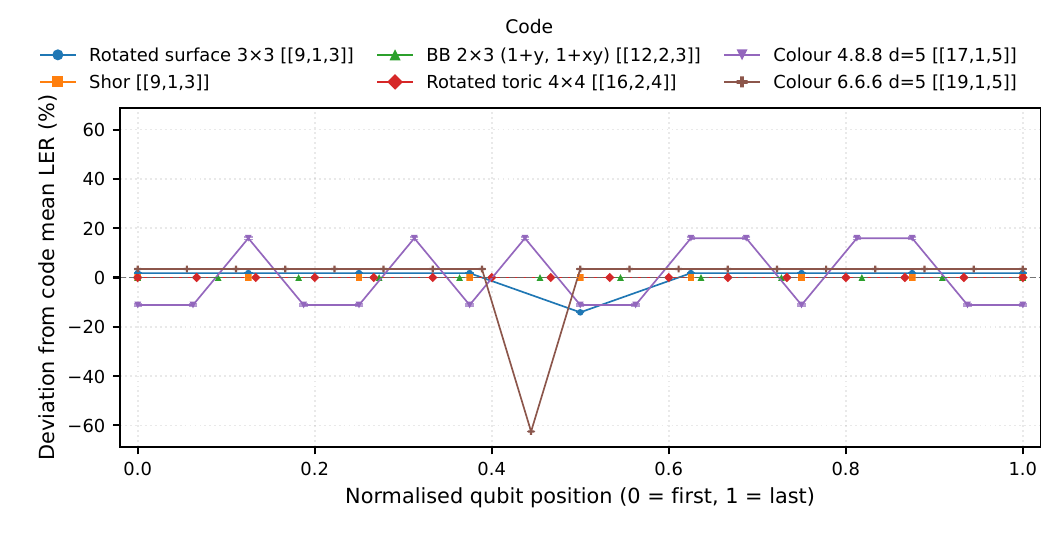}
  \caption{Experiment 2 result: dependence of LER on the location of one elevated-noise
  qubit. The 1BQ distribution has IID rate \(p=10^{-3}\) and
  elevated rate \(h\approx2.1\times10^{-2}\), as determined by the
  identity-probability rule in
  Eq.~\eqref{eq:one-bad-qubit-identity-match}. Each point gives the relative
  deviation, in percent, of the LER at that location from the mean over all elevated-noise-qubit
  locations in the same code. The horizontal axis
  normalises the qubit label separately for each code. Error bars, smaller than the markers, show the numerical interval. The Shor, BB, and rotated toric codes lie on the dashed zero line.}
  \label{fig:hot_qubit_location_ler_deviation}
\end{figure*}

The LER response to one elevated-noise qubit depends on both the code and which of its qubits has the elevated rate.
Figure~\ref{fig:hot_qubit_location_ler_deviation} compares this response across all locations.
The LERs of the Shor, BB, and rotated toric codes change little over the different locations, whereas the rotated surface code has one location approximately \(14\%\) below its mean and the \(4.8.8\) colour code ranges from approximately \(-11\%\) to \(16\%\).
The largest variation occurs for the \(6.6.6\) colour code, where one location lies approximately \(62\%\) below the mean and the remaining locations lie a few percent above it. Section~\ref{sec:interpretation} interprets these results in more detail.

These code-specific differences persist when extending to more codes (Appendix~\ref{app:extended-codes}, \cref{fig:ext_deviation}): some families of codes show zero change in LER (up to numerical precision) as the elevated-noise-qubit location moves; meanwhile, other codes (such as the unrotated \(3\times3\) and \(3\times4\) surface codes and the Star-HGP code, a hypergraph-product (HGP) code, where four to six locations lie more than \(40\%\) below the mean) have substantial location dependence.
Across the tested set, sensitivity to the elevated-noise-qubit location therefore varies substantially among codes.
Experiment 3 compares this baseline with the dependence of LER on the location of a correlated two-qubit channel.

\subsection{Experiment 3: LER Depends on the Location of the Correlated Component}
\label{sec:results:bad-pair}

Experiment 3 addresses questions~\ref{q:noise-strength} and~\ref{q:code-consistency} of the introduction for noise that is both correlated and anisotropic, using the BP model to study the interplay of correlations and anisotropy. Recalling the definition from \cref{sec:noise-models} and \cref{sec:bad-pair-model}, this model assigns an IID single-qubit Pauli channel to each qubit, as well as a correlated two-qubit channel to a particular pair of qubits. This design bears on our guiding questions in two ways. Firstly, for each code, a variation in LER across the locations of the correlated channel reinforces the idea that structure affects logical performance beyond a simple increase in the effective noise strength, as these distributions are all the same up to a permutation of the qubits. Secondly, as with all our experiments, any differing effects across codes emphasise the importance of code choice in the presence of structured noise.

For the BP model, the continuous rates remain fixed at \(p=10^{-3}\) and \(q=2\times10^{-2}\), while the selected unordered pair \((a,b)\) ranges over all possible pairs of qubits.
Because \(p\) and \(q\) remain fixed, varying \((a,b)\) changes only which two code qubits are affected by the correlated channel.
For each code, we plot the LER under the BP model for every location of the selected pair.

\begin{figure*}[t]
  \centering
  \includegraphics[width=\textwidth]{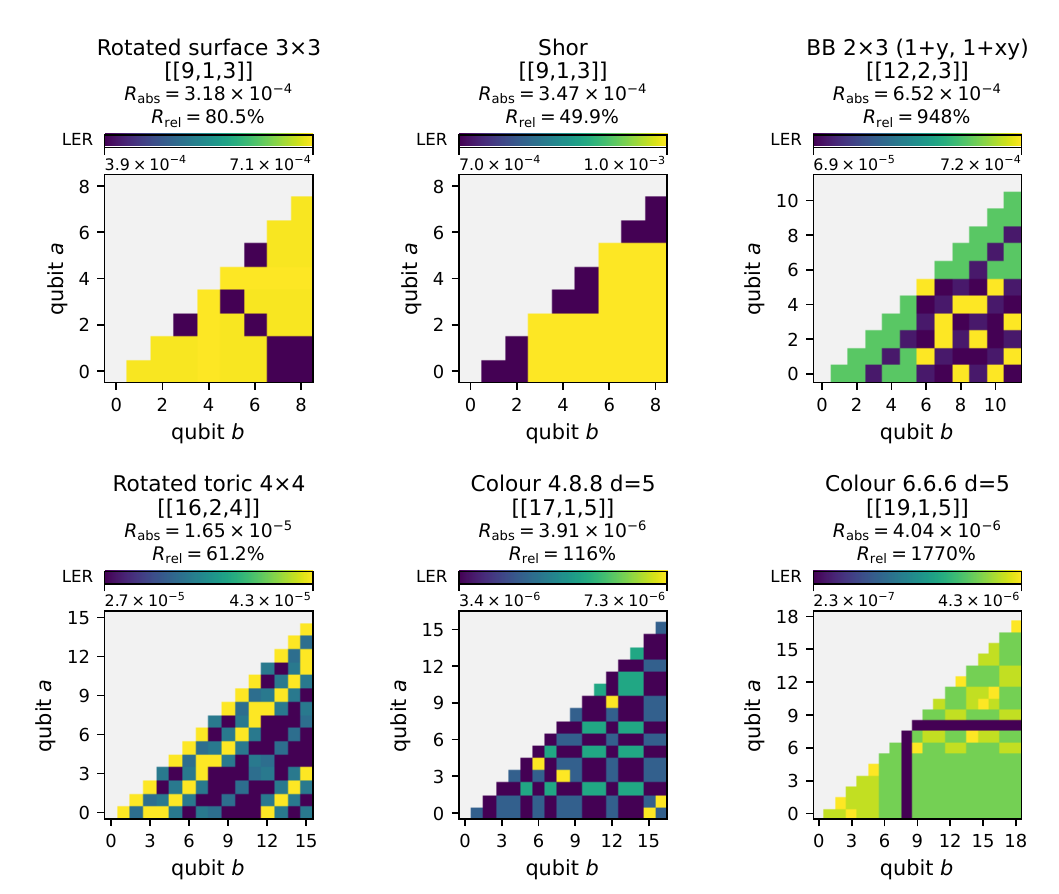}
  \caption{Experiment 3 result: maximum-likelihood LER for every selected-pair location, under the BP model. Each panel
  corresponds to one code, with one cell for each unordered pair
  at \(p=10^{-3}\) and \(q=2\times10^{-2}\). The colour gives the LER for
  that pair. Because the absolute LER differs across codes, each panel uses its
  own colour scale. For the LER \(L_{ab}\) at pair location \((a,b)\), the
  panel titles report the absolute range
  \(R_{\mathrm{abs}}:=\max_{a<b}L_{ab}-\min_{a<b}L_{ab}\) and the relative
  range \(R_{\mathrm{rel}}:=R_{\mathrm{abs}}/\min_{a<b}L_{ab}\), expressed as
  a percentage.}
  \label{fig:hot_link_location_ler_heatmaps}
\end{figure*}

Figure~\ref{fig:hot_link_location_ler_heatmaps} compares these LERs over all (unordered) pairs of qubits in each code.
The qubit indices label the two axes, and the colour of the cell for \((a,b)\) gives the LER when those qubits form the selected pair.
Because the absolute LER differs among codes, the panel for each code uses its own colour scale.
The absolute and relative ranges summarise the variation across pair locations.
The absolute range measures this sensitivity on the LER scale of that code, while the relative range places codes with different absolute LERs on a common scale.

Changing the location of the correlated two-qubit channel has vastly different effects depending on the code. The relative range makes the difference in magnitude explicit, ranging from \(50\%\) for the Shor code to \(1800\%\) for the \(6.6.6\) colour code, while the BB code reaches \(950\%\).
The arrangement of LER values provides a second indication of code dependence. For example, the two \([[9,1,3]]\) codes produce visibly different patterns, and several panels group multiple pair locations into bands or blocks with the same or similar LER.
Since \(p\), \(q\), and the identity probability remain fixed across pair locations within each code, these variations are purely a product of which qubits form the selected pair.

Because every pair location uses the same \(p\) and \(q\), all of these BP distributions have the same identity probability, which equals that of the 1BQ distribution used in Fig.~\ref{fig:hot_qubit_location_ler_deviation}. The LER ranges shown in Figs.~\ref{fig:hot_qubit_location_ler_deviation} and \ref{fig:hot_link_location_ler_heatmaps} therefore measure the sensitivity of each code to two forms of location-dependent noise that differ in the type of anisotropy: an elevated rate on one qubit in the first, and a correlated event on a selected pair of qubits in the second.

Across all six codes, the changes among pair locations in Fig.~\ref{fig:hot_link_location_ler_heatmaps} are substantially larger than the changes among single-qubit locations in Fig.~\ref{fig:hot_qubit_location_ler_deviation}.
This difference suggests that LER is more sensitive to the location of a correlated two-qubit channel than to the location of an elevated rate on one qubit.
The extended code set (Appendix~\ref{app:extended-codes}, \cref{fig:ext_swing_1,fig:ext_swing_2}) includes both stronger and flatter responses: several surface and HGP instances have order-of-magnitude changes across pair locations, while the Steane, \([[15,1,3]]\) tetrahedral, and \([[15,7,3]]\) quantum Hamming codes are constant to numerical precision and the eleven-qubit code is nearly constant.
The extended code set thus confirms that the location of correlated errors can change the LER of a code by an order of magnitude, while the size of this change depends strongly on the code.

To strengthen the argument that correlated noise produces stronger location dependence than independent noise, we perform a more closely matched comparison.
Although Experiments 2 and 3 preserve the same identity probability, Experiment 2 concentrates elevated independent noise on one qubit, whereas Experiment 3 gives additional probability to two-qubit errors on a selected pair of qubits.
The comparison of Experiments 2 and 3 therefore leaves open whether this larger variation in LER is a product of correlations or of the larger number of qubits that receive additional noise in Experiment 3.
Distinguishing these contributions requires an independent reference with elevated rates on the same two selected qubits as the BP distribution.

Experiment 4 therefore compares each BP distribution with a 2BQ reference on the same qubits.
Using the same two qubits preserves the anisotropy, while the identity-probability rule preserves the total probability of a non-identity outcome.
Under these common conditions, the LER difference determines whether the BP distribution is more damaging than its independent reference on the same two qubits.

\subsection{Experiment 4: Correlation versus Anisotropy}
\label{sec:results:bad-pair-reference}

Experiment 4 addresses all three questions of the introduction by comparing correlated noise with an independent reference on the same two qubits. Building on the previous experiments, it determines whether the increased LER caused by the correlated two-qubit channel in Experiment 3, relative to the single-qubit channel in Experiment 2, is due to correlations or to the larger support of the two-qubit channel. To this end, we compare a BP distribution (\cref{sec:bad-pair-model}), which has a two-qubit correlated channel, with a 2BQ distribution (\cref{sec:two-bad-qubit-model}), which has two independent elevated-noise qubits.

We use the identity-probability rule to control for the effective noise strength between these distributions. If the relative performance of a code under these two noise models changes as the location of the correlated channel moves, then the effect of correlations is not accounted for by an increase in effective noise strength. Such a change also provides evidence that simpler models (the independent distributions) cannot account for the variable performance of different codes under correlated noise.

The preceding plots for Experiments 2 and 3 combine two properties of the noise: additional probability is concentrated on a selected pair, and some of that probability belongs to a joint event.
To estimate the logical effect associated with the joint event in isolation, the independent reference must reproduce the anisotropy as closely as possible.
Thus, for every pair of qubits in Fig.~\ref{fig:hot_link_location_ler_heatmaps}, the 2BQ reference uses the elevated rate \(h\) on the same qubits \((a,b)\) as the BP distribution.

Both distributions use an IID rate \(p=10^{-3}\), while the BP distribution has \(q=2\times10^{-2}\).
The rate \(h\) of the 2BQ reference is determined by the identity-probability rule:
\begin{equation}
  P_{\mathrm{2BQ}}(I^{\otimes n};p,h,a,b)
  =
  P_{\mathrm{BP}}(I^{\otimes n};p,q,a,b).
  \label{eq:bad-pair-two-bad-qubit-identity-match}
\end{equation}
The full-distribution expressions in \cref{eq:two-bad-qubit-total-error,eq:bad-pair-total-error} share the IID contribution \((1-p)^{n-2}\) from the qubits outside the selected pair.
Cancelling this factor gives
\begin{equation}
  (1-h)^2
  =
  (1-q)(1-p)^2+q\left(\frac{p}{3}\right)^2,
\end{equation}
and the physical root is therefore
\begin{equation}
  h
  =
  1-
  \sqrt{(1-q)(1-p)^2+q\left(\frac{p}{3}\right)^2}
  \approx1.1\times10^{-2}.
  \label{eq:bad-pair-two-bad-qubit-h}
\end{equation}

Because Experiment 4 compares correlated and independent noise on the same qubits under the identity-probability rule, we plot the logarithm of the ratio of the LERs.
For each pair \((a,b)\), let \(L_{ab}^{\mathrm{BP}}\) and \(L_{ab}^{\mathrm{2BQ}}\) denote the LERs of the BP and matched 2BQ distributions, respectively. The ratio we plot is
\begin{equation}
  \Delta_{ab}
  :=
  \log_{10}
  \frac{
    L_{ab}^{\mathrm{BP}}
  }{
    L_{ab}^{\mathrm{2BQ}}
  }.
  \label{eq:bad-pair-log-ratio}
\end{equation}
Equality corresponds to \(\Delta_{ab}=0\), while \(\Delta_{ab}>0\) means that the code is more vulnerable to the correlated BP distribution than to the 2BQ independent reference constructed with the identity-probability rule on the same selected pair.
The magnitude of \(\Delta_{ab}\) measures the multiplicative separation between the two LERs on a logarithmic scale.

\begin{figure*}[t]
  \centering
  \includegraphics[width=\textwidth]{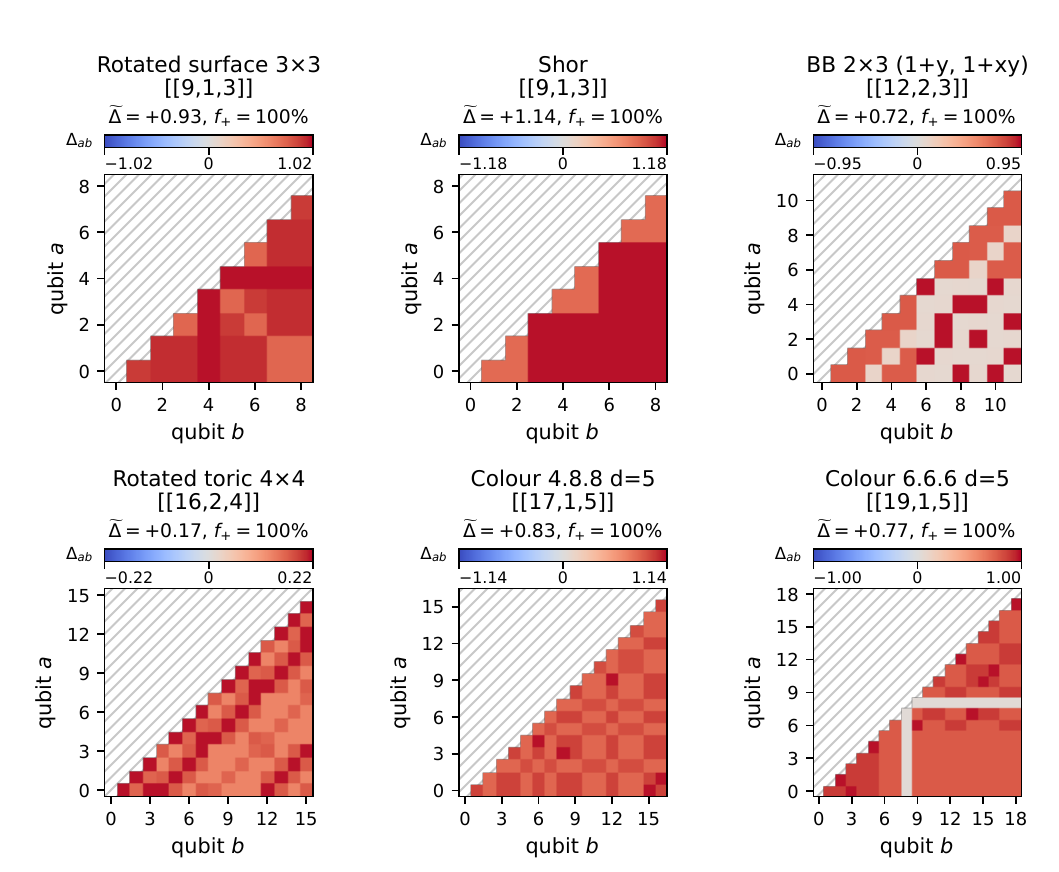}
  \caption{Experiment 4 result: logarithmic LER ratio between the BP model and independent noise on the same
  qubits under the identity-probability rule. Each cell uses the code and pair
  location from Fig.~\ref{fig:hot_link_location_ler_heatmaps} and gives
  \(\Delta_{ab}\) from Eq.~\eqref{eq:bad-pair-log-ratio}, with the
  elevated rate \(h\) of the 2BQ reference determined by
  Eq.~\eqref{eq:bad-pair-two-bad-qubit-h}. Red denotes a larger BP LER,
  white denotes near equality, and blue denotes a larger 2BQ LER.
  Each panel uses its own colour scale, symmetric about zero and set by the largest \(|\Delta_{ab}|\) of that code.
  The panel titles report
  \(\widetilde{\Delta}:=\operatorname{median}_{a<b}\Delta_{ab}\), so that \(10^{\widetilde{\Delta}}\) is the median ratio of the BP LER to the 2BQ LER, and
  \(f_{+}:=\#\{(a,b):\Delta_{ab}>0\}/\#\{(a,b)\}\), expressed as a
  percentage.}
  \label{fig:hot_link_to_matched_two_hot_qubit_log_ler_ratio}
\end{figure*}

Every pair of qubits in the six displayed codes has \(\Delta_{ab}>0\). Because \(\Delta_{ab}\) varies over pair locations in every displayed code, the location dependence of the BP LER differs from that of its 2BQ reference, and this difference is the contribution of correlations.
Thus, throughout Fig.~\ref{fig:hot_link_to_matched_two_hot_qubit_log_ler_ratio}, the BP distribution produces a higher LER than its 2BQ reference constructed with the identity-probability rule.
Across the extended code set (Appendix~\ref{app:extended-codes}, \cref{fig:ext_logratio_swing_1,fig:ext_logratio_swing_2}), almost all pair locations still have \(\Delta_{ab}>0\), but selected locations in rotated surface-code instances with 12, 15, and 18 qubits have \(\Delta_{ab}<0\), reaching approximately \(-0.14\).

The size of this difference depends on both the code and the choice of qubits. The median \(\Delta_{ab}\) ranges from \(0.17\) for the rotated toric code to \(1.14\) for the Shor code, that is, the median BP LER is between \(1.5\) and \(14\) times that of its 2BQ reference, and within the \(6.6.6\) colour code, pairs involving qubit \(8\) have low LER in the BP model and lie close to equality, whereas other pairs produce much larger positive ratios.

The BP and 2BQ distributions compared in this experiment share the selected pair, IID baseline, and identity probability, while their expected Pauli weights differ and only the BP distribution has a nonzero correlation strength.
Matching a different statistic fixes a different value of the elevated rate \(h\) of the selected qubits, which changes the 2BQ probability distribution and thus changes the LER ratios between the correlated and independent distributions. Furthermore, throughout this experiment, the correlation strength \(q\) is fixed.
To study the effects of these parameters on logical error rates, Experiment 5 varies the correlation strength \(q\) and the matching rule to determine when the BP LER remains above its 2BQ reference as the correlation strength, reference construction, and code all change.

\subsection{Experiment 5: Dependence on Correlation Strength and the Matching Rule}
\label{sec:results:independent-replacements}
\label{sec:comparisons}

Experiment 5 addresses questions~\ref{q:noise-strength} and~\ref{q:simpler-models} of the introduction by comparing one correlated model with several independent references, which tests whether independent models can predict the effects of correlated noise. We take a correlated, anisotropic distribution (the BP model of \cref{sec:bad-pair-model} with a fixed selected pair) and compare it to simpler, independent models. To control for the effective noise strength, we use a range of different matching rules, each representing a particular aspect of the correlated noise model. If any of these simpler models replicated the effect of the correlated model on logical performance across a range of quantum codes and correlation strengths, then matching the corresponding statistic would suffice to predict the effects of correlated noise.

Experiments 3 and 4 use a single value of \(q\), and Experiment 4 constructs only the 2BQ reference defined by the identity-probability rule.
The fixed value of \(q\) and this reference permit a direct comparison across pair locations, but they leave unresolved whether the displayed BP--2BQ behaviour persists as \(q\) changes and how it depends on the matching rule used to construct the independent reference.
We address both questions by selecting the pair \((a,b)=(0,1)\) for every code and varying the correlation strength over 20 equally spaced values in the interval
\begin{equation}
  0\leq q\leq 2.5\times10^{-3}.
  \label{eq:correlation-strength-sweep-range}
\end{equation}
The IID rate remains \(p=10^{-3}\).
The pair \((0,1)\) is a fixed choice, and Experiment 4 shows that the BP--2BQ comparison under the identity-probability rule also changes with the pair location.
At each value of \(q\), the elevated rate \(h=h_f(q)\) of the 2BQ reference is determined by the matching rules for each of the four statistics defined in Sec.~\ref{sec:matching_rules}.
For the function \(f\) that defines a given statistic, every reference satisfies the condition
\begin{equation}
  \left\langle f\right\rangle_{\mathrm{2BQ}}(p,h_f(q),a,b)
  =
  \left\langle f\right\rangle_{\mathrm{BP}}(p,q,a,b),
  \label{eq:matching-rule-strength-sweep}
\end{equation}
where \(f\in\{\chi_I,w,\chi_{\widetilde{\mathcal W}_1^{(ab)}},\chi_{\widetilde{\mathcal W}_2^{(ab)}}\}\), corresponding respectively to the identity-probability rule, the expected-Pauli-weight rule, the selected-pair weight-one marginal rule, and the selected-pair weight-two marginal rule, with the statistics defined in Appendix~\ref{app:matching-rules}.
For each statistic, the plotted reference uses the physical solution satisfying \(h_f(0)=p\).
The model-specific probabilities and all four solutions for \(h_f(q)\) are given in Appendix~\ref{app:marginals}.
The two selected-pair marginal rules leave different pair probabilities unmatched, allowing us to test whether this difference changes the BP--2BQ LER comparison.
For \(q>0\), the selected-pair weight-one marginal rule preserves the BP probability of a weight-one error on the selected pair, but the resulting 2BQ reference has a lower weight-two error probability. For this rule \(h_f(q)<p\) when \(q>0\), so the reference places the two qubits of the selected pair slightly below the IID rate.
Conversely, the selected-pair weight-two marginal rule preserves the BP weight-two error probability, but independence requires larger one-qubit error probabilities on the selected qubits, so the resulting 2BQ reference has a higher weight-one error probability.
The exact expressions of Appendix~\ref{app:marginals} show that both inequalities hold for every \(q>0\), and Table~\ref{tab:marginals} in Appendix~\ref{app:marginals} gives their leading-order form when \(p^2\ll pq\ll p,q\), that is, when \(p\ll q\ll1\).
Because the sweep has \(q\leq2.5\,p\) and therefore lies outside this regime throughout, the plotted rates \(h_f(q)\) are obtained from the full matching equations in Appendix~\ref{app:marginals}, rather than from the leading-order expressions in Table~\ref{tab:marginals}.

\begin{figure*}[t]
  \centering
  \includegraphics[width=\textwidth]{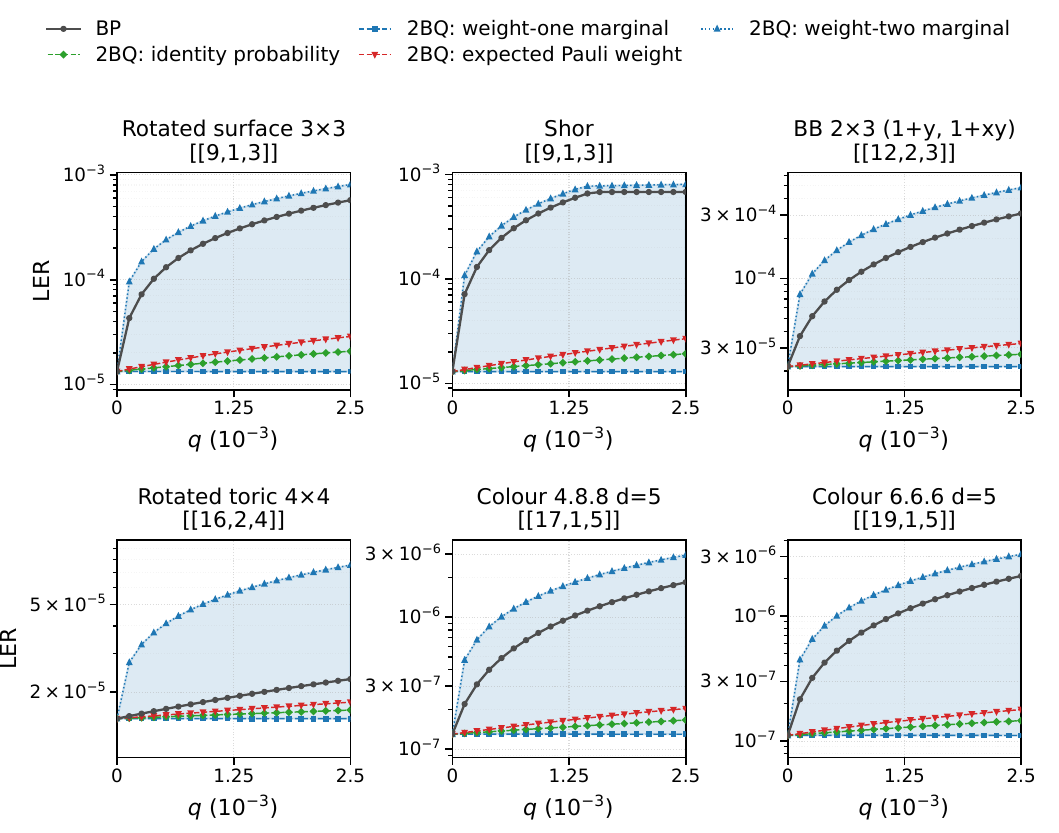}
  \caption{Experiment 5 result: BP LER and four matched 2BQ reference curves. Every
  panel reports calculations for the selected pair \((0,1)\) and the IID
  rate \(p=10^{-3}\), with 20 equally spaced values over
  \(0\leq q\leq2.5\times10^{-3}\). The black curve gives the BP LER.
  The 2BQ references use the identity-probability rule (green diamonds), the
  expected-Pauli-weight rule (red triangles), the selected-pair weight-one
  marginal rule (blue squares, dashed), and the selected-pair weight-two
  marginal rule (blue triangles, dotted). The shaded band spans the two
  selected-pair references.}
  \label{fig:hot_link_and_matched_two_hot_qubit_ler_curves}
\end{figure*}

At \(q=0\), the BP distribution and all four 2BQ references reduce to the same IID distribution, so their LERs coincide in every panel of Fig.~\ref{fig:hot_link_and_matched_two_hot_qubit_ler_curves}.
At every positive sampled value of \(q\), the curves in all six panels have the same strict ordering.
From lowest to highest, the LERs correspond to the 2BQ references constructed with the selected-pair weight-one marginal rule, identity-probability rule, and expected-Pauli-weight rule, followed by the BP distribution and then the 2BQ reference constructed with the selected-pair weight-two marginal rule.
The two selected-pair references therefore place the BP LER between them throughout the displayed range: the reference constructed with the selected-pair weight-one marginal rule lies below BP, while the reference constructed with the selected-pair weight-two marginal rule lies above it.
This bracket shows why the matching rule must be specified when comparing correlated and independent noise: two 2BQ references on the same qubits can give opposite conclusions about whether correlations cause higher LERs.
The references constructed with the identity-probability and expected-Pauli-weight rules also lie below BP in all six panels.

The extended code set (Appendix~\ref{app:extended-codes}, \cref{fig:ext_curves_1,fig:ext_curves_2}) preserves the same ordering for most codes. The exceptions are the rotated surface codes on 12, 15, and 18 qubits, for which the BP LER lies below the reference constructed with the expected-Pauli-weight rule at every \(q>0\), by up to \(0.07\), \(0.07\), and \(0.11\) in \(\log_{10}\) of the LER ratio, respectively. For the 18-qubit instance, the BP LER also lies below the reference constructed with the identity-probability rule, by up to \(0.03\). These are the same codes for which some pair locations have \(\Delta_{ab}<0\) in Experiment 4. For the unrotated \([[18,1,3]]\) surface code, the BP LER and the reference constructed with the expected-Pauli-weight rule agree within the numerical precision for \(q\leq9.2\times10^{-4}\) and separate only at larger \(q\).

For the codes and noise models we consider, no displayed 2BQ reference reproduces the BP LER consistently across all codes and correlation strengths \(q\).
In all six panels of \cref{fig:hot_link_and_matched_two_hot_qubit_ler_curves}, the LER curve for the BP distribution remains separated from every 2BQ reference for \(q>0\). Notably, the size of each separation depends on the code and \(q\), and the ``closest'' 2BQ reference is not consistent across the codes studied.
Taken together, these comparisons show that the effects of correlations depend strongly on the code.

These conclusions concern the tested small codes under code-capacity Pauli noise.
Within this setting, the BP--2BQ LER comparison depends on the code, \(q\), and matching rule.
Circuit-level and threshold-scale regimes remain separate questions.

The pair-location dependence established in Experiments 3 and 4 raises the possibility of noise-aware optimisation, that is, of choosing or designing codes that are more resilient to correlations. We explore this possibility in Sec.~\ref{sec:optimization}, in which we vary physical-qubit labellings and stabilizer codes under a fixed BP model. Before doing so, we interpret the numerical results in more detail in Sec.~\ref{sec:interpretation} and relate them to the questions posed in the introduction.

\section{Interpretation of Numerical Experiments}
\label{sec:interpretation}

In this section we discuss how the simulations in the previous section answer each of the questions posed in the introduction in the negative. The first question is about the extent to which the effects of structured noise are a consequence of an increase in the effective noise strength. The second question is whether the effects of structured noise on LERs are consistent across codes, or whether the strength of the effect varies significantly across codes. Finally, the third question is whether any variability in performance caused by structured noise can be predicted by simpler noise models in a consistent way across a range of codes. Effectively, these questions all concern the extent to which the nuances of structured noise are important for accurate simulations.

Across all our simulations, we see that altering each part of the structure of the noise affects the LER of each code in a unique, often very significant way. Experiments 1, 4, and 5 show that the effects of correlations are not well captured by standard statistics of effective noise strength. Experiments 2, 3, and 4 show that the effect of noise structure is highly non-uniform across codes, with correlations and anisotropy affecting each code differently. These same experiments emphasise the importance of anisotropy for logical performance. Experiment 1 supports this by contrast: under the isotropic UC model every code responds to the correlation strength in the same qualitative way, which suggests that the code dependence seen in the other experiments arises from how the anisotropy relates to the stabilizer structure of each code.
Finally, Experiments 4 and 5 together show that none of the four statistics we test reproduces the BP LER across all codes, which suggests that there is no simple way to model correlated noise with independent models, especially when accounting for anisotropy.

The effects of correlations in structured noise are not well captured by any of the independent models that we study. This is true across both the UC model and the BP model, despite matching the effective noise strength across models.
This suggests that the deleterious effects of correlations on decoding are not captured by any single summary statistic such as the number or weight of errors, because they depend on where the correlated errors fall relative to the logical operators of each code, as we show below for the 6.6.6 colour code.
Code distance does not supply this information either: it guarantees correction of errors up to weight \(\lfloor(d-1)/2\rfloor\) but does not classify errors above that weight, and errors of equal weight can have different logical consequences.
Since we simulate maximum-likelihood decoding with complete knowledge of the noise model and perfect syndrome extraction, this difference is not due to suboptimal decoding, but reflects how the correlated noise interacts with the code itself.

The UC model gives a higher LER than its IID reference for every code, even under the expected-Pauli-weight rule. Increasing the proportion of the noise coming from correlated errors raises the LER of every code in the same qualitative way, although the size of the rise depends on the code (\cref{fig:uniform_correlations_matching_rules}). Because all qubits in this model have identical error rates, no pair location is distinguished, so the location dependence seen in Experiments 2--4 is absent by construction, and the stabilizer structure of each code has less room to shape the response. While this noise model is simplistic, it shows that correlated noise has a definite, negative effect beyond an increase in effective noise strength.

The matched 2BQ model also captures the effects of the BP model poorly. Under the identity-probability rule the BP LER exceeds that of the 2BQ reference at every pair location of the six displayed codes, by an amount that depends on the code and on the location (\cref{fig:hot_link_to_matched_two_hot_qubit_log_ler_ratio}). The median ratio of the two LERs, \(10^{\widetilde{\Delta}}\), is \(1.5\) for the rotated toric code, between \(5.3\) and \(8.6\) for the BB, colour, and rotated surface codes, and \(13.9\) for the Shor code. For every displayed code except the rotated toric code, the correlated channel therefore raises the LER by more than a factor of five over an independent reference with the same identity probability, even though the decoder has full knowledge of the noise structure.

Comparing the different matching rules shows that this conclusion holds for several notions of effective noise strength. In \cref{fig:hot_link_and_matched_two_hot_qubit_ler_curves}, the reference constructed with the selected-pair weight-two marginal rule is the closest to the BP LER for most of the displayed codes. Its accuracy nevertheless varies strongly between codes, even within this limited set: it is the closest reference for the Shor code, but it is the least accurate of the four rules for the rotated toric code, where the references constructed with the expected-Pauli-weight and identity-probability rules are much closer to the BP LER. While we do not perform simulations matching every possible statistic of the BP model, none of the four rules we test gives a 2BQ reference whose LER follows the BP LER across all codes. This suggests that there is no simple way to emulate the effects of correlations with independent noise models across a range of codes, even when the correlated models are themselves simple.

The size of this effect also depends on where the selected pair sits. Within each code, \(\Delta_{ab}\) varies across pair locations (\cref{fig:hot_link_to_matched_two_hot_qubit_log_ler_ratio}), and the pair locations with the largest \(\Delta_{ab}\) are largely those with the highest BP LER in \cref{fig:hot_link_location_ler_heatmaps}. How much the effect varies follows from how many kinds of pair location a code has. The Shor code, formed by concatenating two three-qubit repetition codes, has only two: pairs within one repetition block and pairs spanning two blocks. Its heatmaps in both figures therefore show the same two-level pattern.

The 6.6.6 colour code shows the most striking location dependence among our codes, and also the simplest to explain, because a single qubit, qubit 8, behaves differently from all the others. Its behaviour follows from comparing the noise models to the smallest logical operators of the code.
At low noise, elevated-noise qubits are disproportionately damaging when they lie on the support of low-weight logical operators, because fewer other errors are then needed to complete a logical operator. Since this code has distance 5, we enumerate its weight-5 logical operators and find that every qubit except qubit 8 is in the support of at least one of them.\footnote{In the triangular layout of the colour code, the smallest logical operators are the minimal strings connecting the three boundaries, and qubit 8 is the centre of the triangle, which no weight-5 string visits.}
Therefore, laying out the code to concentrate the higher error rates on this qubit leads to improved performance, as seen in \cref{fig:hot_qubit_location_ler_deviation,fig:hot_link_location_ler_heatmaps}.

\Cref{fig:hot_link_location_ler_heatmaps} also shows that pairs containing this qubit are unusually resistant to correlated errors. The mechanism is the same, since correlated noise only changes which errors occur and with what probability. The correlated two-qubit channel acts on both qubits of the selected pair in a single error, so if both qubits belong to one of the smallest logical operators, a weight-3 error on that operator, which can already cause a logical failure, takes only two events: the correlated error and one independent error. Under the IID model the same error takes three independent events. Since qubit 8 belongs to none of these operators, pairs that include it bring no logical operator closer.

These effects of structured noise are sufficiently non-uniform across codes that a slight change in the noise structure can change which of two comparable codes has the lower LER.
In \cref{fig:hot_link_location_ler_heatmaps}, the LER of the 6.6.6 colour code ranges from \(2.3\times10^{-7}\) to \(4.3\times10^{-6}\) over the locations of the selected pair, while that of the 4.8.8 colour code ranges from \(3.4\times10^{-6}\) to \(7.3\times10^{-6}\). Because these ranges overlap, which of the two codes has the lower LER depends on where the selected pair falls in each code.
Both codes encode one logical qubit with distance 5, so the comparison is a fair one. Under independent noise the 6.6.6 colour code has the lower LER despite using two more physical qubits, because it has fewer minimum-weight logical operators, so whenever the 4.8.8 colour code has the lower LER, the reversal reflects the structure of the noise.
Code choice is usually settled by other factors, such as the number of physical qubits needed for a given distance and rate, and absolute LERs of different codes mostly reflect those properties (\cref{sec:results:optimization}). This example shows that where the noise and its correlations fall can be another such factor, strong enough to swap which of two comparable codes performs better, and so can favour a code that looks suboptimal by its size alone.
In the following section, we show that knowledge of the noise model allows us to exploit this dependence to select better codes.

\section{Optimising Codes Against Noise Models}
\label{sec:optimization}
\label{sec:code-choice}

The numerical experiments in \cref{sec:results} establish that one feature of structured noise, the location of a correlated channel, can strongly affect the LER of a fixed code.
Experiment 3 obtains this result by holding the code fixed and estimating the LER at all \(\binom{n}{2}\) locations of the selected pair.
When the selected pair is known, the code can instead be adapted by fixing the noise at that location and changing which code qubit occupies each physical qubit. We first reinterpret Experiment 3 as an LER-minimisation experiment. If each pair location is interpreted as an implementation of the code obtained by relabelling its qubits, then the LERs of Experiment 3 give the LER variation available from such implementations of the same code under the same physical noise.

When the code may also be changed, the choice of code can itself be optimised. Changing the stabilizers, rather than only relabelling the qubits of a code, gives a much wider range of possibilities for improving the ability to detect and correct, for example, two-qubit correlated errors.
To test this separate possibility, we estimate the LER under maximum-likelihood decoding for the same BP distribution, using the result to guide an evolutionary search through randomly generated stabilizer codes.
Comparing these codes with the relabelled fixed codes measures how much further the LER falls when the stabilizer group can change.
We keep the noise model fixed across both optimisation methods to separate the benefit of adapting the implementation of a fixed code from the benefit of selecting different stabilizers.

\subsection{Relabelling Fixed Codes}
\label{sec:results:optimization}
Relabelling uses knowledge of the noise to choose which code qubit occupies each physical qubit, in the same spirit as earlier studies of fixed codes on qubits with non-uniform error rates~\cite{demarti_performance_2022,khosravani_heterogeneous_2026}.
To relate a complete relabelling to the pair locations of Experiment 3, write the original stabilizer generators as
\begin{equation}
  g_\alpha=\bigotimes_{i=0}^{n-1} g_{\alpha,i},
  \label{eq:stabilizer-generators}
\end{equation}
where \(g_{\alpha,i}\in\{I,X,Y,Z\}\) is the Pauli factor of the generator \(g_\alpha\) on code qubit \(i\).
A relabelling is a permutation \(\pi\in S_n\) of all \(n\) code qubits, where \(S_n\) is the symmetric group on \(n\) elements.
If code qubit \(i\) is mapped to physical qubit \(\pi(i)\), then the Pauli at physical qubit \(j\) is \(g_{\alpha,\pi^{-1}(j)}\), and the relabelled generators are
\begin{equation}
  g_\alpha^{(\pi)}
  =
  \bigotimes_{j=0}^{n-1} g_{\alpha,\pi^{-1}(j)} .
  \label{eq:relabeled-stabilizer-generators}
\end{equation}
The identity labelling \(\pi(i)=i\) gives the original code presentation.
Under \(\pi\), code qubit \(\pi^{-1}(j)\) occupies physical qubit \(j\).
In particular, the code qubits \(\pi^{-1}(0)\) and \(\pi^{-1}(1)\) occupy the fixed physical selected pair, while the remaining code qubits can occupy the remaining physical qubits in different ways.

Relabelling the code under fixed noise is equivalent to moving the selected pair under the original code presentation.
Let \(U_\pi\) be the unitary that moves the state of qubit \(i\) to qubit \(\pi(i)\), so that \(g_\alpha^{(\pi)}=U_\pi g_\alpha U_\pi^\dagger\), and let \(\mathcal U_\pi(\rho)=U_\pi\rho\, U_\pi^\dagger\).
Conjugating both the code and the noise by \(U_\pi^\dagger\) only renames qubits and leaves the LER unchanged, so the relabelled code under \(\mathcal N_{\mathrm{BP}}(p,q,0,1)\) has the LER of the original code under
\begin{equation}
  \begin{aligned}
    &\mathcal U_\pi^{-1}\circ\mathcal N_{\mathrm{BP}}(p,q,0,1)\circ\mathcal U_\pi\\
    &\qquad=\mathcal N_{\mathrm{IID}}(p)\circ\mathcal C_{\pi^{-1}(0)\,\pi^{-1}(1)}(q)\\
    &\qquad=\mathcal N_{\mathrm{BP}}\bigl(p,q,\pi^{-1}(0),\pi^{-1}(1)\bigr).
  \end{aligned}
  \label{eq:relabelled-bp-channel}
\end{equation}
The first equality holds because \(\mathcal N_{\mathrm{IID}}(p)\) applies the same channel to every qubit, so the renaming moves only the two-qubit channel.
Writing \(L(\pi)\) for the LER of the relabelled code and \(L_{ab}\) for the LER of Experiment 3 at pair location \((a,b)\), we therefore have
\begin{equation}
  L(\pi)=L_{ab},
  \qquad
  \{a,b\}=\{\pi^{-1}(0),\pi^{-1}(1)\}.
  \label{eq:relabelling-ler-pair-location}
\end{equation}
Relabellings that place the same two code qubits on the selected pair thus have the same LER, however they arrange the other \(n-2\) code qubits, and the \(n!\) relabellings of a code take at most \(\binom{n}{2}\) different LER values, all of which are estimated by Experiment 3.
The lowest LER among all relabellings is \(\min_{a<b}L_{ab}\), the lowest LER over the pair locations of that code, which \cref{fig:hot_link_location_ler_heatmaps} shows for six codes and \cref{app:extended-codes} for all 19.

\begin{figure*}[t]
\centering
\includegraphics[width=0.7\textwidth]{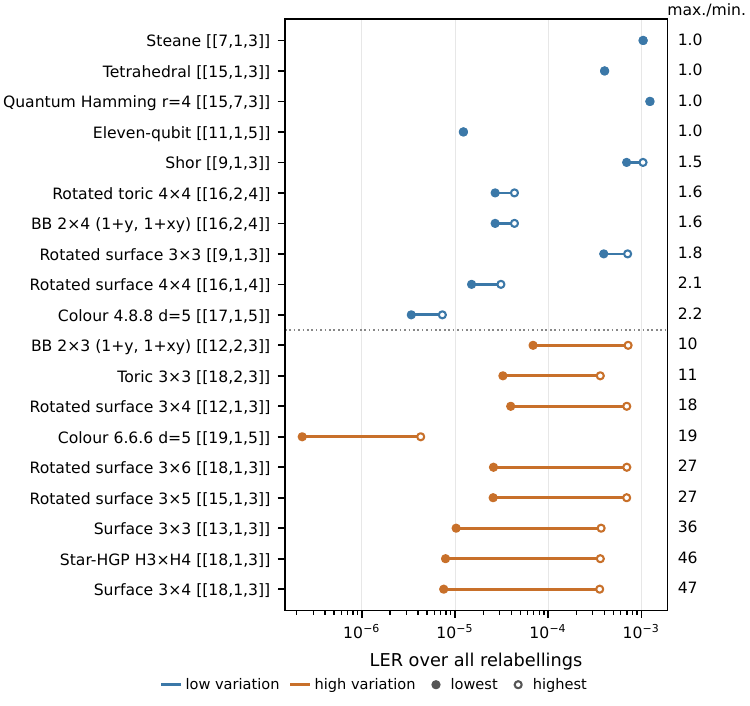}
\caption{Range of the LER over all qubit relabellings of each code under the BP model with selected pair \((0,1)\), \(p=10^{-3}\), and \(q=2\times10^{-2}\). Filled markers give the lowest LER, open markers give the highest, and the right-hand column gives their ratio. Codes whose highest LER is less than a factor of \(10^{0.5}\) above their lowest form the low-variation group (blue), and the remaining codes form the high-variation group (orange).}
\label{fig:relabelling_ler_range}
\end{figure*}

For each of the 19 codes of \cref{app:code-set}, \cref{fig:relabelling_ler_range} shows the range of the LER over all relabellings, at the rates \(p=10^{-3}\) and \(q=2\times10^{-2}\) of Experiments 3 and 4, together with the ratio of the highest to the lowest LER. For the six displayed codes, this ratio equals \(1+R_{\mathrm{rel}}\), with \(R_{\mathrm{rel}}\) written as a fraction, of \cref{fig:hot_link_location_ler_heatmaps}.
The codes differ in size, distance, and number of logical qubits, which already set their LER under independent noise, so the figure compares the length of each bar rather than its position.

Figure~\ref{fig:relabelling_ler_range} shows that the max./min. ratio ranges from \(1.0\) for codes whose relabellings have equal or nearly equal LER to \(47\) for the unrotated \(3\times4\) \([[18,1,3]]\) surface code.
Among the codes whose LER changes appreciably under relabelling, the Shor and \([[9,1,3]]\) rotated surface codes have small ratios of \(1.5\) and \(1.8\).
By contrast, the \([[12,2,3]]\) BB code, several surface-code instances, and the Star-HGP code vary by more than one order of magnitude.

Taken together, the max./min. ratios show that pair-location dependence can be used to lower LER by relabelling a fixed code under a known BP distribution.
The available reduction is strongly code-dependent: some codes admit order-of-magnitude differences among their relabellings, whereas others remain nearly unchanged under relabelling. The Steane, tetrahedral, quantum Hamming, and eleven-qubit codes have ratios between \(1.000\) and \(1.002\), so relabelling gains nothing or almost nothing for them. Among the remaining fifteen codes the smallest ratio is \(1.5\), for the Shor code, whose lowest-LER relabelling has an LER \(33\%\) below that of its highest-LER relabelling. For these fifteen codes, the choice of relabelling therefore changes the LER under correlated noise by more than \(30\%\) without changing the code, which shows that learning the structure of the noise and optimising against it can yield a substantial gain.

\begin{figure*}[t]
\centering
\includegraphics[width=\textwidth]{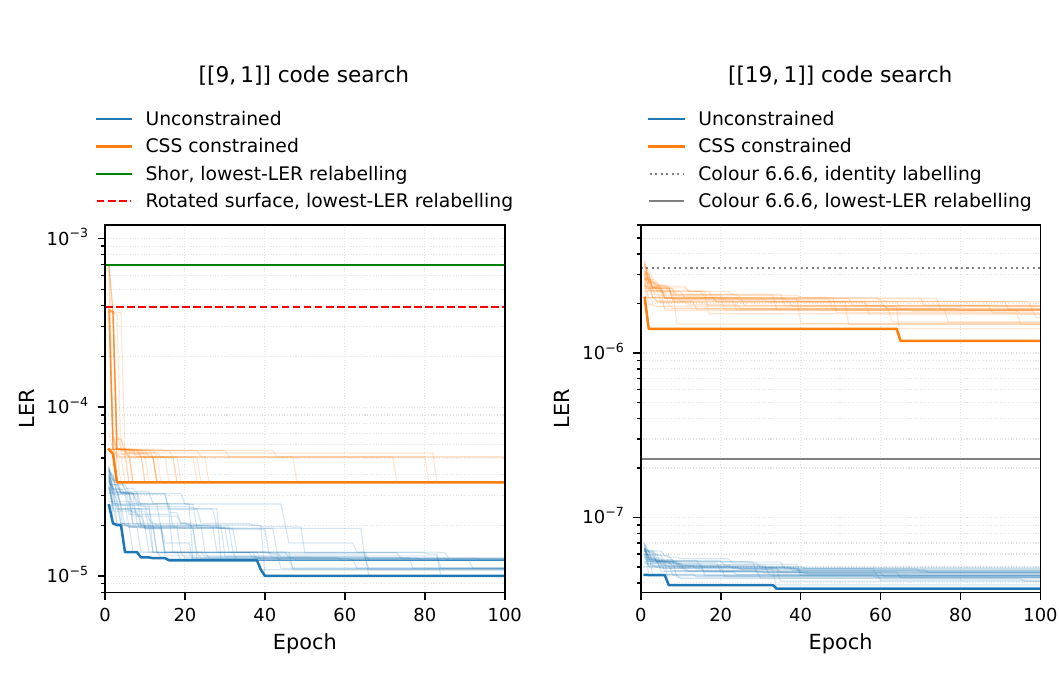}
\caption{ML LER during stabilizer-code search under the fixed BP distribution used in Fig.~\ref{fig:relabelling_ler_range}. The left and right panels search \([[9,1]]\) and \([[19,1]]\) codes, respectively. For each code size and constraint, 30 independent runs of the evolutionary search explore randomly generated candidate stabilizer codes, and each faint trace records one run, sampled once per epoch. The bold trace of each colour gives the lowest LER reached by any of these runs up to that epoch. Blue traces are unconstrained and orange traces are constrained to Calderbank--Shor--Steane (CSS) codes. The horizontal lines give fixed-code baselines under the same physical noise: the lowest-LER Shor and rotated surface code relabellings for \([[9,1]]\), and the identity labelling and lowest-LER relabelling of the 6.6.6 colour code for \([[19,1]]\). Each trace value is a lower bound on the ML LER, which exceeds it by at most \(8.2\times10^{-10}\) for \([[9,1]]\) and \(1.7\times10^{-8}\) for \([[19,1]]\) (Appendix~\ref{app:ml-decoding}).}
\label{fig:stabilizer_code_search_ler_trajectories}
\end{figure*}

\subsection{Searching Stabilizer Codes}
\label{sec:results:code-search}
Figure~\ref{fig:relabelling_ler_range} shows that changing which code qubits occupy the physical qubits can lower the LER while preserving the stabilizer group.
Relabelling explores only different placements of a fixed code, so we now enlarge the search by allowing the stabilizer group to change.
To perform this search, we adapt the evolutionary stabilizer-code search of Webster and Browne~\cite{webster_engineering_2025}.
Webster and Browne use the undetectable error rate as the fitness objective for this search, defining it as the total probability of nontrivial logical Pauli errors with trivial syndrome.
Their numerical demonstrations use IID depolarising and biased Pauli noise~\cite{webster_engineering_2025}.
The same search has also been adapted to minimise decoded logical failure rates under biased Pauli noise, in both the code-capacity and circuit-level settings~\cite{zen_optimizing_2026}.

Our objective is the same as it was in the previous optimisation problem: to minimise LER under the same BP distribution.
Because estimating LER with sufficient precision is tractable for the small codes studied here, we replace the undetectable error rate with the LER under maximum-likelihood decoding, as we have used throughout this paper, and use that to rank candidate codes.

Under the same noise used in Fig.~\ref{fig:relabelling_ler_range}, we initialise independent searches with randomly generated \([[9,1]]\) and \([[19,1]]\) codes.
The unconstrained searches start from random stabilizer codes, while the CSS-constrained searches are restricted to Calderbank--Shor--Steane (CSS) codes and start from random CSS codes.
For each code size and constraint, Fig.~\ref{fig:stabilizer_code_search_ler_trajectories} contains 30 such searches, each of which explores further candidate codes through the evolutionary procedure.
The horizontal lines correspond to qubit relabellings of some known codes. Three of them give the lowest LER among all relabellings of a code, so falling below one of these lines demonstrates a reduction that no relabelling of that code attains.

Figure~\ref{fig:stabilizer_code_search_ler_trajectories} shows that the lowest LER reached among the unconstrained \([[9,1]]\) searches is more than one order of magnitude below the lowest-LER relabellings of both the Shor code and the rotated surface code.
The lowest LER reached among the unconstrained \([[19,1]]\) searches is also between \(4.2\) and \(6.2\) times lower than the lowest-LER relabelling of the 6.6.6 colour code.
Thus, for both code sizes, the stochastic search finds stabilizer groups with lower LER than every relabelling of the displayed fixed codes.

The CSS constraint changes this comparison in the \([[19,1]]\) panel.
The lowest LER reached among the CSS-constrained searches is approximately one third of the identity-labelling value for the 6.6.6 colour code, yet remains above its lowest-LER relabelling.
Moreover, a separate search initialised from that relabelling finds no code with a demonstrably lower LER. Its best candidate has an LER between \(2.2\times10^{-7}\) and \(2.4\times10^{-7}\), an interval that contains the \(2.28\times10^{-7}\) of the starting relabelling.
While the absence of an improvement could be a consequence of the optimisation method used, these observations suggest that constraints on the code may make it computationally expensive to find codes with a lower LER than known codes.

The relabelling and stabilizer-search calculations hold the BP distribution fixed.
The first varies where the code qubits are placed, while the second samples different stabilizer groups through a stochastic search.
Consequently, Figs.~\ref{fig:relabelling_ler_range} and~\ref{fig:stabilizer_code_search_ler_trajectories} show that knowledge of the noise model and its inherent correlations can guide code implementation strategies in the same way that knowledge of Pauli bias guides optimisation via Clifford deformation~\cite{zen_optimizing_2026}.

\section{Conclusion}
\label{sec:conclusion}
\noindent

Our results show that structured noise can cause significant variations in code performance across codes, noise models, and qubit layouts. Noise models matched in identity probability or expected Pauli weight can produce very different LERs, and for the BP model the size of this difference depends strongly on the code and on the location of the pair. Under structured noise, code choice therefore affects logical performance beyond what noise-independent parameters such as distance predict. Two directions for future work follow: finding better proxies for code performance under a particular noise model, and improving both the characterisation of device noise and the decoders that can use it.

All of our simulations show that the standard quantum error-correction benchmark, the LER under IID noise, is insufficient to capture code behaviour under structured noise. This benchmark still provides useful information about a code, such as its distance through the low-noise scaling of the LER. However, we show that even for toy noise models with a few structural elements, the LER can exceed, by more than an order of magnitude, that of an independent reference constructed with the identity-probability rule.

Because our simulations use code-capacity toy noise models, they do not support code-specific or model-specific performance claims about real-world experiments, which also involve circuit-level noise, hardware constraints, and circuit transpilation. We suspect that the broad conclusions extend to these regimes, for the reasons given in Sec.~\ref{sec:introduction}.

This emphasises the importance of detailed, accurate noise models for real devices when predicting QEC outcomes. Noise models differ in granularity: the simplest beyond IID may capture the error rate of each individual qubit, while more advanced methods can describe correlations between errors across qubits and time steps~\cite{harper_learning_2023,hockings_scalable_2025,white_unifying_2025}. This is likely to be particularly relevant for near-term QEC experiments, where the space-time volume and circuit distance of each experiment are small and even small correlated errors can have a significant impact on decoding performance.

Accurate noise modelling creates a corresponding need for noise-aware decoding. While noise models can be used for more accurate simulation, decoders that can efficiently use this extra information can achieve better logical performance than standard decoders that assume IID noise~\cite{lee_scalable_2026}. Efficiency is particularly important for code optimisation, where decoding is a subroutine that is repeated many times. In this paper we use maximum-likelihood decoding, which is noise-aware but does not scale beyond small codes. With this in mind, efficient representations of structured noise, and decoders that can use this information, could lead to significantly improved QEC performance in noisy devices.

\begin{acknowledgments}
O.C. is supported by the Sydney Quantum Academy.
This project is funded through the Department of Defence Advanced Strategic Capabilities Accelerator (ASCA).
This research was supported by Monash eResearch capabilities, including M3.
This research used the Australian Research Data Commons (ARDC) Nectar Research Cloud.
The ARDC is enabled by the Australian Government's National Collaborative Research Infrastructure Strategy (NCRIS).
The authors used Claude (Anthropic) and GPT models (OpenAI) for software development, language editing, and manuscript revision.
The authors reviewed and verified all code, results, and text, and take full responsibility for the content of this work.
\end{acknowledgments}

\appendix
\crefalias{section}{appendix}
\crefalias{subsection}{appendix}
\onecolumngrid

\section{Code Set and Construction Conventions}
\label{app:code-set}
\noindent
Figure~\ref{fig:relabelling_ler_range} lists the codes used for the relabelling study.
The figure reports LER values; this appendix records how the listed stabilizer presentations were obtained.
All parameters are quoted as \([[n,k,d]]\).
The displayed set contains 19 stabilizer codes.

Most codes were generated with the constructors of the qLDPC package~\cite{perlin2023qldpc}.
The Shor and eleven-qubit codes use fixed stabilizer presentations, while the two colour codes use our own colour-code constructors.
Surface and toric codes are small planar or periodic CSS presentations of the surface-code family~\cite{dennis_topological_2002}, and the rotated layouts follow Ref.~\cite{bombin_optimal_2007}. The 4.8.8 and 6.6.6 colour codes are two-dimensional
colour-code patches; the 6.6.6 code belongs to the triangular odd-distance family with \(n=(3d^2+1)/4\), and the 4.8.8 code is the distance-5 square-octagon patch~\cite{bombin2006topological,landahl2011fault}.
The Steane and Shor codes are standard small benchmarks~\cite{Shor1995SchemeReducingDecoherence,steane_error_1996}, and the \([[15,7,3]]\) quantum Hamming code is the CSS code built from the classical Hamming code of length 15~\cite{steane_simple_1996}. The \([[15,1,3]]\) tetrahedral code from qLDPC~\cite{knill_threshold_1996,bombin_topological_2007} and the
fixed \([[11,1,5]]\) eleven-qubit code~\cite{calderbank_quantum_1998} are included as additional small stabilizer codes with the parameters shown in Fig.~\ref{fig:relabelling_ler_range}.

The Star-HGP code is built from two explicit binary seed matrices,
\begin{equation}
H_3^\star=
\begin{pmatrix}
0&1&1\\
1&0&1
\end{pmatrix},
\qquad
H_4^\star=
\begin{pmatrix}
0&0&1&1\\
0&1&0&1\\
1&0&0&1
\end{pmatrix}.
\label{eq:star-hgp-seed-matrices}
\end{equation}
For seed checks \(H_1\in\mathbb{F}_2^{m_1\times n_1}\) and \(H_2\in\mathbb{F}_2^{m_2\times n_2}\), the hypergraph-product CSS checks are
\begin{align}
H_X &=
\left[
H_1\otimes I_{n_2}
\;\middle|\;
I_{m_1}\otimes H_2^T
\right],
\label{eq:hypergraph-product-x-checks}
\\
H_Z &=
\left[
I_{n_1}\otimes H_2
\;\middle|\;
H_1^T\otimes I_{m_2}
\right].
\label{eq:hypergraph-product-z-checks}
\end{align}
With \(H_1=H_3^\star\) and \(H_2=H_4^\star\), this gives \(n=n_1 n_2 + m_1 m_2=18\) and the \([[18,1,3]]\) Star-HGP code~\cite{tillich2014quantum}.

The two BB codes use the same compact construction at two small orders.
For cyclic orders \((\ell,m)\), consider the quotient ring
\begin{equation}
\mathbb{F}_2[x,y]/(x^\ell-1,y^m-1),
\label{eq:bivariate-bicycle-ring}
\end{equation}
let \(M_x=S_\ell\otimes I_m\) and \(M_y=I_\ell\otimes S_m\) be the corresponding cyclic-shift matrices, with \(S_k\) the \(k\times k\) cyclic shift, and for polynomials \(a\) and \(b\) in this ring set \(A=a(M_x,M_y)\) and \(B=b(M_x,M_y)\).
The CSS checks are
\begin{equation}
H_X=\left[A\;\middle|\;B\right],
\qquad
H_Z=\left[B^T\;\middle|\;A^T\right].
\label{eq:bivariate-bicycle-css-checks}
\end{equation}
In particular, we use the codes corresponding to \(a(x,y)=1+y\) and \(b(x,y)=1+xy\) with \((\ell,m)=(2,3)\) and \((2,4)\), giving \(2\ell m=12\) and \(16\) physical qubits.
These are small instances of the bivariate-bicycle construction.
Larger examples of the same family are studied in Ref.~\cite{bravyi2024high}.

\section{\texorpdfstring{Noise Model Definitions}{Noise Model Definitions}}
\label{sec:explicit-models}
\noindent
We now name and define each noise model of interest in our benchmarks.
The general decomposition in \cref{eq:uncorr-corr-composition} of Appendix~\ref{app:matching-rules} gives the generic rule for how we build correlated noise models by composition.

Composition allows one, in practice, to combine noise mechanisms and produce models that are more faithful descriptions of real noise.
However, we must note that we are not aiming to provide a complete framework for evaluating the quality of codes in the presence of real hardware noise.

We now define the models and the parameters associated to them.
The diagram in \cref{fig:noise_model_cartoons} categorises these models and gives the basic intuition.
Panel (a) shows the IID reference (\cref{sec:iid-baseline}), panel (b) the UC model (\cref{sec:uniform-corr}), panel (c) the 1BQ model (\cref{sec:one-bad-qubit-model}), panel (d) the 2BQ reference (\cref{sec:two-bad-qubit-model}), and panel (e) the BP model (\cref{sec:bad-pair-model}).

\subsection{Independent and Identically Distributed (IID) Model}
\label{sec:iid-baseline}
\noindent
The \(n\)-qubit IID model is
\begin{equation}
  \mathcal{N}_{\mathrm{IID}}(p) = \bigcirc_{i=0}^{n-1} \mathcal{D}_i(p).
\end{equation}
We denote the corresponding probability distribution by \(P_{\mathrm{IID}}(E;p)\).
It satisfies \(P_{\mathrm{IID}}(E;p)=\prod_{i=0}^{n-1} P_i(E_i;p)\) for \(E\in\overline{\mathcal P}_n\), where \(P_i(E_i;p)\) is the probability assigned to \(E_i\) by \(\mathcal D_i(p)\).
In particular, \(P_i(I;p)=1-p\) and \(P_i(R;p)=p/3\) for \(R\in\{X,Y,Z\}\).
The only parameter is \(p\), the IID rate, which sets the error probability of every qubit. This model is independent and isotropic.

\subsection{Uniform Correlated (UC) Model}
\label{sec:uniform-corr}
\noindent
The UC model is correlated and isotropic. Its distribution is in fact invariant under every permutation of the qubit labels $\{0, \dots, n-1\}$, which implies identical one-qubit marginals.
Writing the set of all pairs of qubits as
\begin{equation}
  \mathcal{A}_{\mathrm{all}}=\{(i,j):0\le i<j\le n-1\},
\end{equation}
we define
\begin{equation}\label{eqn:uni-corr-model}
  \mathcal{N}_{\mathrm{UC}}(p,q)
  := \mathcal{N}_{\mathrm{IID}}(p)\circ
  \Bigl(\bigcirc_{(i,j)\in\mathcal{A}_{\mathrm{all}}} \mathcal{C}_{ij}(q)\Bigr).
\end{equation}
We denote the corresponding probability distribution by \(P_{\mathrm{UC}}(E;p,q)\).
The parameters are \(p\), the IID rate, and \(q\), the correlation strength, which is the probability of the two-qubit channel on every pair of qubits.
Setting \(q=0\) reduces the model to IID noise.
This noise pattern is physically unrealistic for a local device, where correlated faults typically follow connectivity, separation, or shared hardware components.
On the other hand, it is exactly the noise model we need when we try to isolate the effect of correlation from the effect of stabilizer structure and anisotropy.

\subsection{One-Bad-Qubit (1BQ) Model}
\label{sec:one-bad-qubit-model}
\noindent
For a qubit \(c\), define
\begin{equation}\label{eq:one-bad-qubit}
  \mathcal{N}_{\mathrm{1BQ}}(p,h,c)
  = \mathcal{D}_c(h)\circ \Bigl(\bigcirc_{i\ne c}\mathcal{D}_i(p)\Bigr).
\end{equation}
We denote the corresponding probability distribution by \(P_{\mathrm{1BQ}}(E;p,h,c)\).
The parameters are \(p\), the IID rate, \(h\), the elevated rate on the elevated-noise qubit, and the choice of elevated-noise qubit $c \in \{0, \dots, n-1\}$.

\subsection{Two-Bad-Qubit (2BQ) Model}
\label{sec:two-bad-qubit-model}
\noindent
For elevated-noise qubits \(a,b\), define
\begin{equation}
  \mathcal{N}_{\mathrm{2BQ}}(p,h,a,b)
  = \mathcal{D}_a(h) \circ \mathcal{D}_b(h) \circ
  \Bigl(\bigcirc_{i\notin\{a,b\}}\mathcal{D}_i(p)\Bigr).
\end{equation}
We denote the corresponding probability distribution by \(P_{\mathrm{2BQ}}(E;p,h,a,b)\).
The parameters are \(p\), the IID rate, \(h\), the elevated rate, and the location \((a,b)\) of the two elevated-noise qubits.

\subsection{Bad-Pair (BP) Model}
\label{sec:bad-pair-model}
\noindent
If the selected pair is \((a,b)\) with \(a<b\), we define
\begin{equation}
  \mathcal{N}_{\mathrm{BP}}(p,q,a,b)
  = \mathcal{N}_{\mathrm{IID}}(p) \circ \mathcal{C}_{ab}(q).
\end{equation}
We denote the corresponding probability distribution by \(P_{\mathrm{BP}}(E;p,q,a,b)\).
The parameters are \(p\), the IID rate, \(q\), the correlation strength, which is the probability of the Pauli-uniform joint event on the selected pair, and the discrete pair location \((a,b)\).
Conditional on the joint event, each weight-two Pauli \(R_aS_b\), with \(R,S\in\{X,Y,Z\}\), occurs with probability \(1/9\). This model is both correlated and anisotropic.

\section{Maximum-Likelihood Decoding and LER Bounds}
\label{app:ml-decoding}
\noindent
For a stabilizer code, maximum-likelihood decoding accounts for error degeneracy by selecting, for each syndrome, the logical coset with the largest total probability~\cite{Terhal2015QuantumErrorCorrection}.
This sum over stabilizer-equivalent errors is the quantity evaluated by our numerical calculation.

A Pauli probability distribution on \(n\) qubits can assign nonzero probability to \(4^n\) outcomes, so enumerating all of them quickly becomes costly even for the small codes considered here.
We therefore enumerate a subset \(\mathcal R\subseteq\overline{\mathcal P}_n\).
For each \(E\in\mathcal R\), the calculation determines its syndrome \(s(E)\) and logical Pauli \(\ell(E)\) and accumulates
\begin{align}
  \widetilde P_{\ell s}
  &:=
  \sum_{\substack{E\in\mathcal R:\\
                  s(E)=s,\,\ell(E)=\ell}}
  P(E),
  \label{eq:enumerated-logical-coset-probability}\\
  P_{\mathrm{tail}}
  &:=1-\sum_{E\in\mathcal R}P(E),
  \label{eq:ml-tail-probability}
\end{align}
where \(P_{\mathrm{tail}}\) is the total probability of the omitted outcomes.
Applying the same ML rule to the enumerated outcomes gives the failure probability among them,
\begin{equation}
  L_{\min}
  :=(1-P_{\mathrm{tail}})
    -\sum_s\max_\ell\widetilde P_{\ell s}.
  \label{eq:enumerated-ml-logical-error-rate}
\end{equation}

Let \(P_{\ell s}:=\sum_{E:\,s(E)=s,\,\ell(E)=\ell}P(E)\), where the sum runs over all of \(\overline{\mathcal P}_n\) and \(\ell(E)\) is the logical class of \(E\) relative to a fixed representative of its syndrome, and let \(L_{\mathrm{ML}}:=1-\sum_s\max_\ell P_{\ell s}\) be the full-distribution ML LER.
Rigby, Olivier, and Jarvis analyse the corresponding calculation over a subset of errors and show that the value obtained by assigning every omitted outcome to logical failure exceeds the full-distribution ML LER by at most the omitted probability $P_{\mathrm{tail}}$~\cite{Rigby2020OptimizingShortStabilizer}.
Although their applications use independent Pauli errors, the bound itself depends only on the total probability \(P_{\mathrm{tail}}\).
It therefore applies unchanged to the correlated probability distributions considered here:
\begin{equation}
  L_{\min}
  \le
  L_{\mathrm{ML}}
  \le
  L_{\min}+P_{\mathrm{tail}}
  =:L_{\max}.
  \label{eq:ml-ler-tail-bound}
\end{equation}
Because the omitted outcomes carry total probability \(P_{\mathrm{tail}}\), this interval remains valid if they change which logical coset is most probable for a syndrome.
The interval is therefore a deterministic numerical bound, distinct from sampling uncertainty.
For \(L_{\min}>0\), the relative error incurred by using either \(L_{\min}\) or \(L_{\max}\) to estimate \(L_{\mathrm{ML}}\) is at most
\begin{equation}
  \frac{P_{\mathrm{tail}}}{L_{\min}}.
  \label{eq:ml-ler-relative-error-bound}
\end{equation}
Every LER used to construct the figures satisfies the pointwise criterion \(P_{\mathrm{tail}}/L_{\min}\leq 0.02\), except the unconstrained \([[19,1]]\) traces in Fig.~\ref{fig:stabilizer_code_search_ler_trajectories}, whose comparisons we state as intervals.
The case \(L_{\min}=L_{\max}=0\) is an exact zero, whereas \(L_{\min}=0<L_{\max}\) has no finite relative-error certificate.

\section{Matching-Rule Definitions}
\label{app:matching-rules}
\noindent
This appendix collects the formal definitions of the statistics and matching rules used in Sec.~\ref{sec:matching_rules} and in Experiments 1--5.

Each correlated noise model is specified by its uncorrelated and correlated components separately:
\begin{equation}
\mathcal{N} = \mathcal{N}_{\mathrm{uncorr}} \circ \mathcal{N}_{\mathrm{corr}}.
\label{eq:uncorr-corr-composition}
\end{equation}
Because the phaseless Pauli group \(\overline{\mathcal P}_n\) is abelian, Pauli channels commute, and the order of composition in Eq.~\eqref{eq:uncorr-corr-composition} does not change the resulting probability distribution, which is the convolution of the component distributions defined in Sec.~\ref{sec:noise-construction}.

Each statistic is the expectation of a function \(f:\overline{\mathcal P}_n\to\mathbb R\) of the Pauli outcome under the probability distribution \(P_M\) of model \(M\),
\begin{equation}\label{eq:statistic-expectation}
  \langle f\rangle_M(\theta)
  := \sum_{E\in\overline{\mathcal P}_n} f(E)P_M(E;\theta),
\end{equation}
and each matching rule equates one such expectation between a target and a reference distribution.
The following definition is useful to write sets of outcomes as expectation values: for a set \(A\subseteq\overline{\mathcal P}_n\) of Pauli outcomes, its characteristic function is
\begin{equation}
  \chi_A(E)
  :=
  \begin{cases}
    1, & E\in A,\\
    0, & E\notin A.
  \end{cases}
\end{equation}
Then \(\langle\chi_A\rangle_M\) is the probability that the Pauli outcome belongs to \(A\) under model \(M\).
Here and below, by an abuse of notation, \(\chi_I\) denotes the characteristic function of the identity event.

The first statistic we use is the probability of the identity event, that is,
\begin{equation}
\label{eq:PIrule}
  \langle\chi_I\rangle_M(\theta)
  = P_M(I^{\otimes n};\theta).
\end{equation}
The probability of any non-identity outcome is
\(1-\langle\chi_I\rangle_M(\theta)\). For a target distribution
\(P_T\) and a reference distribution \(P_R\), the identity-probability rule requires
\begin{equation}
  \label{eq:match-identity-probability}
  \langle\chi_I\rangle_T
  =
  \langle\chi_I\rangle_R.
\end{equation}
We also compare two instances of the same distribution family \(P_M\).
In this comparison, \(\theta'\) specifies the fixed reference distribution and
\(\theta\) varies so that the target distribution has the same identity
probability. That is, we choose $\theta$ such that
\begin{equation}
  \langle\chi_I\rangle_M(\theta)
  =
  \langle\chi_I\rangle_M(\theta').
\end{equation}
In Experiment 1, \(\theta'=(p_0,0)\) and \(\theta=(p(q),q)\).
The corresponding target--reference and same-family equalities apply to every
other matching rule considered below.

Section~\ref{sec:matching_rules} introduces the expected Pauli weight.
For a phaseless Pauli string \(E\in\overline{\mathcal{P}}_n\), we use \(w(E)\) to denote the weight of \(E\), that is, the number of qubits on which \(E\) is non-identity. The expected Pauli weight under model \(M\) is (as a specific case of Eq.~\eqref{eq:statistic-expectation})
\begin{equation}
  \label{eq:expected-weight-definition}
  \langle w\rangle_M(\theta)
  =
  \sum_{E\in\overline{\mathcal{P}}_n} w(E)P_M(E;\theta).
\end{equation}
This is the mean number of non-identity qubits in a Pauli string drawn from
\(P_M(E;\theta)\). For target and reference distributions \(P_T\) and \(P_R\),
the expected-Pauli-weight rule gives the first equality below. For two
instances of the same family \(P_M\), \(\theta'\) again specifies the fixed
reference distribution and \(\theta\) varies to satisfy the second equality:
\begin{equation}
  \label{eq:match-expected-weight}
  \langle w\rangle_T
  =
  \langle w\rangle_R,
  \qquad
  \langle w\rangle_M(\theta)
  =
  \langle w\rangle_M(\theta').
\end{equation}
Naturally, two distributions compared under the expected-Pauli-weight rule do not
necessarily have the same identity probability. Furthermore, this statistic
(as well as the previous one) does not account for anisotropy: two
distributions can have the same expected Pauli weight even if one is uniform
across all qubits and one is anisotropic.

Section~\ref{sec:matching_rules} introduces the selected-pair weight-one and weight-two marginal rules.
We consider the marginal probabilities of weight-one and weight-two outcomes on the selected pair.
The weight-one marginal is the probability that exactly one selected qubit is non-identity, whereas the weight-two marginal is the probability that both selected qubits are non-identity.
Both definitions sum over every Pauli outcome on the remaining qubits, so each depends only on the restriction of the outcome to the selected pair.
These quantities therefore describe how probability is divided between errors affecting exactly one or both selected qubits.
We now define them rigorously.

The sets of weight-one and weight-two Pauli outcomes on the selected pair \((a,b)\) are
\begin{equation}
  \begin{aligned}
    \mathcal{W}_1^{(ab)}
      &:= \{R_a I_b : R\in\{X,Y,Z\}\}
        \cup \{I_a S_b : S\in\{X,Y,Z\}\},\\
    \mathcal{W}_2^{(ab)}
      &:= \{R_a S_b : R,S\in\{X,Y,Z\}\}.
  \end{aligned}
\end{equation}
For \(r\in\{1,2\}\), the corresponding set of full Pauli outcomes is
\begin{equation}
  \widetilde{\mathcal W}_r^{(ab)}
  :=
  \left\{
    E\otimes F:
    E\in\mathcal W_r^{(ab)},\
    F\in\overline{\mathcal P}_{n-2}
  \right\}.
\end{equation}
Here \(\overline{\mathcal P}_{n-2}\) is the phaseless Pauli group on the remaining \(n-2\) qubits, that is, on the qubits \(\{0,\dots,n-1\}\setminus\{a,b\}\), and \(E\otimes F\) denotes the \(n\)-qubit Pauli string that acts as \(E\) on the selected pair and as \(F\) on the remaining qubits, so \(\widetilde{\mathcal W}_r^{(ab)}\) contains every $n$-qubit Pauli string whose restriction to the selected pair has weight \(r\).
The selected-pair weight-\(r\) marginal probability under model \(M\) is therefore
\begin{equation}
  \label{eq:selected-pair-event-probability}
  \left\langle
    \chi_{\widetilde{\mathcal W}_r^{(ab)}}
  \right\rangle_M(\theta)
  =
     \sum_{E\in\mathcal W_r^{(ab)}}
     \sum_{F\in\overline{\mathcal P}_{n-2}}
     P_M(E\otimes F;\theta).
\end{equation}
The outer sum ranges over the weight-\(r\) outcomes on the selected pair, while the inner sum explicitly marginalises over every Pauli outcome on the remaining qubits.

The selected-pair weight-\(r\) marginal rule equates this probability between a target distribution \(P_T\) and a reference distribution \(P_R\):
\begin{equation}
  \label{eq:match-selected-pair}
  \left\langle\chi_{\widetilde{\mathcal W}_r^{(ab)}}\right\rangle_T
  =
  \left\langle\chi_{\widetilde{\mathcal W}_r^{(ab)}}\right\rangle_R.
\end{equation}
For \(r=1\), the selected-pair weight-one marginal rule fixes the probability that exactly one of the qubits \(a\) and \(b\) is non-identity.
For \(r=2\), the selected-pair weight-two marginal rule fixes the probability that both qubits are non-identity.
Each rule leaves the other selected-pair marginal probability unconstrained.
Since we are largely interested in noise models with an important two-qubit component, matching the probability that both selected qubits are non-identity retains more useful information about the target model.

The rules we present are intended as examples of a broader comparison framework for parametric models.
It is likely that narrower, platform-specific experiments would benefit from different matching rules.

\section{\texorpdfstring{Probabilities and Matching Solutions}{Probabilities and Matching Solutions}}
\label{app:marginals}
\noindent
{This appendix lists the identity probabilities, expected Pauli weights, and selected-pair probabilities of the 2BQ (\cref{sec:two-bad-qubit-model}) and BP (\cref{sec:bad-pair-model}) models that enter the matching rules of Appendix~\ref{app:matching-rules}, together with the resulting elevated rate \(h\) of the 2BQ reference.}
These results supply the elevated rates \(h\) used in Experiments 2, 4, and 5 and the entries of Table~\ref{tab:marginals}.
Throughout, \(\langle\chi_I\rangle_M\), \(\langle w\rangle_M\), and \(\langle\chi_{\widetilde{\mathcal W}_r^{(ab)}}\rangle_M\) denote the statistics defined in \cref{eq:PIrule,eq:expected-weight-definition,eq:selected-pair-event-probability}.

\subsection{Selected-Pair Probabilities}
\noindent
In the 2BQ model the two selected qubits fail independently, each with probability \(h\).
Exactly one of them is therefore non-identity with probability \(2h(1-h)\), and both are non-identity with probability \(h^2\):
\begin{equation}
  \label{eq:two-bad-qubit-pair-marginals}
  \begin{aligned}
    \left\langle\chi_{\widetilde{\mathcal W}_1^{(ab)}}\right\rangle_{\mathrm{2BQ}}(p,h,a,b)
    &=2h(1-h),\\
    \left\langle\chi_{\widetilde{\mathcal W}_2^{(ab)}}\right\rangle_{\mathrm{2BQ}}(p,h,a,b)
    &=h^2.
  \end{aligned}
\end{equation}

The BP model composes the IID baseline with a pair channel that fires with probability \(q\), so we condition on whether the pair channel fires.
If it does not fire, only the IID baseline acts on the selected qubits, and it produces an error of weight one with probability \(2p(1-p)\) and an error of weight two with probability \(p^2\).
If it fires, it applies a Pauli error \(R_aS_b\) with \(R,S\in\{X,Y,Z\}\).
The IID baseline cancels this error on a given selected qubit only when it applies the same Pauli there, which occurs with probability \(p/3\) independently on each qubit.
Given that the pair channel fires, the selected pair therefore carries an error of weight one with probability \(2(p/3)(1-p/3)\) and an error of weight two with probability \((1-p/3)^2\).
Weighting the two cases by \(1-q\) and \(q\) gives
\begin{equation}
  \label{eq:bad-pair-w1-exact}
  \left\langle\chi_{\widetilde{\mathcal W}_1^{(ab)}}\right\rangle_{\mathrm{BP}}(p,q,a,b)
  =2(1-q)p(1-p)
    +2q\left(\frac p3\right)\left(1-\frac p3\right),
\end{equation}
\begin{equation}
  \label{eq:bad-pair-w2-exact}
  \left\langle\chi_{\widetilde{\mathcal W}_2^{(ab)}}\right\rangle_{\mathrm{BP}}(p,q,a,b)
  =(1-q)p^2
    +q\left(1-\frac p3\right)^2.
\end{equation}
For small \(p\), these expand as
\begin{align}
  \left\langle\chi_{\widetilde{\mathcal W}_1^{(ab)}}\right\rangle_{\mathrm{BP}}(p,q,a,b)
  &=2p-\frac43pq+O(p^2),\\
  \left\langle\chi_{\widetilde{\mathcal W}_2^{(ab)}}\right\rangle_{\mathrm{BP}}(p,q,a,b)
  &=q-\frac23pq+p^2+O(p^2q).
\end{align}
Table~\ref{tab:marginals} drops the \(p^2\) term in the regime \(p^2\ll pq\ll p,q\).

\begin{table}[t]
  \centering
  \renewcommand{\arraystretch}{1.35}
  \setlength{\tabcolsep}{10pt}
  \begin{tabular}{llcc}
    \toprule
    \textbf{Matched statistic} & \textbf{Model} &
    \(\langle\chi_{\widetilde{\mathcal W}_1^{(ab)}}\rangle_M\) &
    \(\langle\chi_{\widetilde{\mathcal W}_2^{(ab)}}\rangle_M\) \\
    \midrule
    None (target) & \(\mathrm{BP}\) & \(2p-\frac{4}{3}pq\) & \(q-\frac{2}{3}pq\) \\
    \midrule
    \(\langle\chi_I\rangle\) & \(\mathrm{2BQ}\) & \(2p+q\) & \((p+q/2)^2\) \\
    \(\langle w\rangle\) & \(\mathrm{2BQ}\) & \(2p+2q\) & \((p+q)^2\) \\
    \(\langle\chi_{\widetilde{\mathcal W}_1^{(ab)}}\rangle\) & \(\mathrm{2BQ}\) & \(2p-\frac{4}{3}pq\) & \(p^2\) \\
    \(\langle\chi_{\widetilde{\mathcal W}_2^{(ab)}}\rangle\) & \(\mathrm{2BQ}\) & \(2\sqrt q\) & \(q-\frac{2}{3}pq\) \\
    \bottomrule
  \end{tabular}
  \caption{Selected-pair probabilities of the 2BQ reference under each matching rule. The last two columns give the probabilities that exactly one or both selected qubits are non-identity under the model \(M\) named in each row. The first row gives the BP target. In each 2BQ row, the elevated rate \(h\) has been eliminated by equating the statistic listed in the first column with its value under the BP target, and the rows follow the order of the matching rules in Sec.~\ref{sec:matching_rules}. The entries use the regime \(p^2\ll pq\ll p,q\). Selected-pair probabilities are given in Eqs.~\eqref{eq:two-bad-qubit-pair-marginals}, \eqref{eq:bad-pair-w1-exact}, and \eqref{eq:bad-pair-w2-exact}. Identity-probability and expected-Pauli-weight formulas appear in Eqs.~\eqref{eq:two-bad-qubit-total-error}, \eqref{eq:bad-pair-total-error}, \eqref{eq:two-bad-qubit-average-weight}, and \eqref{eq:bad-pair-average-weight}.}
  \label{tab:marginals}
\end{table}

\subsection{Identity Probability and Expected Pauli Weight}
\label{app:full-distribution-statistics}
\noindent
The identity-probability and expected-Pauli-weight rules constrain the full distribution rather than the selected pair, so we now evaluate both statistics for the 1BQ (\cref{sec:one-bad-qubit-model}), 2BQ, and BP models.

The 1BQ model has independent qubits, with one qubit at the elevated rate \(h\) and the remaining \(n-1\) at the IID rate \(p\).
The identity therefore occurs with probability
\begin{equation}
  \label{eq:one-bad-qubit-total-error}
  \left\langle\chi_I\right\rangle_{\mathrm{1BQ}}(p,h,c)
  = (1-p)^{n-1}(1-h).
\end{equation}
The same product argument for the 2BQ model has \(n-2\) background factors \(1-p\) and two selected-qubit factors \(1-h\):
\begin{equation}
  \label{eq:two-bad-qubit-total-error}
  \left\langle\chi_I\right\rangle_{\mathrm{2BQ}}(p,h,a,b)
  = (1-p)^{n-2}(1-h)^2.
\end{equation}
For the BP model we again condition on the pair channel.
When it does not fire, the IID baseline must leave both selected qubits unchanged, which has probability \((1-p)^2\).
When it fires, the IID baseline must cancel the weight-two Pauli of the pair channel, which has probability \(p/3\) on each selected qubit.
The remaining \(n-2\) qubits contribute \((1-p)^{n-2}\) in both cases, so
\begin{equation}
  \label{eq:bad-pair-total-error}
  \begin{aligned}
    \left\langle\chi_I\right\rangle_{\mathrm{BP}}(p,q,a,b)
    &=(1-p)^{n-2}
      \left[(1-q)(1-p)^2+q\left(\frac{p}{3}\right)^2\right].
  \end{aligned}
\end{equation}
All three identity probabilities contain the factor \((1-p)^{n-2}\), which cancels from the identity-probability rule and leaves the reduced equations used in Experiments 2 and 4.

The expected Pauli weight is the sum of the one-qubit non-identity probabilities.
In the 2BQ model, each of the \(n-2\) background qubits contributes \(p\) and each selected qubit contributes \(h\), so
\begin{equation}
  \label{eq:two-bad-qubit-average-weight}
  \left\langle w\right\rangle_{\mathrm{2BQ}}(p,h,a,b)
  = (n-2)p+2h.
\end{equation}
In the BP model, the qubits outside the selected pair again contribute \((n-2)p\).
If the pair channel does not fire, which has probability \(1-q\), the selected qubits contribute \(2p\).
If it fires, each selected qubit remains non-identity unless the IID baseline cancels the Pauli of the pair channel, so the selected qubits contribute \(2(1-p/3)\).
The law of total probability then gives
\begin{equation}
  \label{eq:bad-pair-average-weight}
  \left\langle w\right\rangle_{\mathrm{BP}}(p,q,a,b)
  = (n-2)p+2p(1-q)+2q\left(1-\frac{p}{3}\right).
\end{equation}
The common term \((n-2)p\) cancels from the expected-Pauli-weight rule.

\subsection{Matching Solutions}
\noindent
Let \(h_f(q)\) denote the elevated rate of the 2BQ reference that satisfies Eq.~\eqref{eq:matching-rule-strength-sweep} for the statistic \(\langle f\rangle\).
For the identity-probability rule, \(h_f(q)=1-\sqrt{(1-q)(1-p)^2+q(p/3)^2}\), the physical root in Eq.~\eqref{eq:bad-pair-two-bad-qubit-h}.
For the expected-Pauli-weight rule, equating Eqs.~\eqref{eq:two-bad-qubit-average-weight} and \eqref{eq:bad-pair-average-weight} gives
\begin{equation}
  h_f(q)
  =p(1-q)+q\left(1-\frac{p}{3}\right).
\end{equation}

For the selected-pair weight-one marginal rule, equating \(2h(1-h)\) with Eq.~\eqref{eq:bad-pair-w1-exact} gives a quadratic in \(h\).
We take its lower root,
\begin{equation}
  h_f(q)
  =\frac{1-\sqrt{
      1-4(1-q)p(1-p)
      -4q(p/3)(1-p/3)}}{2},
\end{equation}
because it reduces to \(h_f(0)=p\) at \(q=0\) and stays below \(1/2\).

For the selected-pair weight-two marginal rule, equating \(h^2\) with Eq.~\eqref{eq:bad-pair-w2-exact} gives
\begin{equation}
  h_f(q)
  =\sqrt{(1-q)p^2+q\left(1-\frac p3\right)^2}.
\end{equation}

In the regime \(p^2\ll pq\ll p,q\) of Table~\ref{tab:marginals}, these solutions reduce to
\begin{align}
  h_f(q) &\approx p+\frac q2,
  &f&=\chi_I,\\
  h_f(q) &\approx p+q,
  &f&=w,\\
  h_f(q) &\approx p\left(1-\frac{2q}{3}\right),
  &f&=\chi_{\widetilde{\mathcal W}_1^{(ab)}},\\
  h_f(q) &\approx\sqrt q,
  &f&=\chi_{\widetilde{\mathcal W}_2^{(ab)}}.
\end{align}
The weight-one solution therefore remains on the single-qubit scale \(p\) and satisfies \(h_f(q)<p\) for \(q>0\), because the pair channel moves probability from weight-one to weight-two outcomes on the selected pair, whereas the weight-two solution scales as \(\sqrt q\).
The weight-two solution reproduces \(\langle\chi_{\widetilde{\mathcal W}_2^{(ab)}}\rangle\) of the BP model by raising \(\langle\chi_{\widetilde{\mathcal W}_1^{(ab)}}\rangle\) in the 2BQ model above its BP value.

\FloatBarrier
\section{\texorpdfstring{Extended Code Set}{Extended Code Set}}
\label{app:extended-codes}
\noindent
{The figures in the main text show six codes. The figures in this appendix show the same experiments for the 19 codes of Appendix~\ref{app:code-set}, using the same parameters, plotted quantities, and matching rules as their main-text counterparts. The set of codes is therefore the only difference between corresponding figures.}
The exceptions are Experiments 3 and 4. The absolute LER of Experiment 3 differs by orders of magnitude between codes, so the panels there divide each code's LER by its lowest LER over pair locations. The panels of Experiment 4 subtract the lowest \(\Delta_{ab}\) of each code. In both experiments the codes are grouped by the resulting variation, with one colour scale per group, and Fig.~\ref{fig:relabelling_ler_range} summarises the LER range of each code for Experiment 3. A uniform panel then means that the quantity does not depend on the location of the selected pair, and the lowest value of each code is reported in the panel.

\begin{figure}[!ht]
  \centering
  \includegraphics[width=0.86\textwidth]{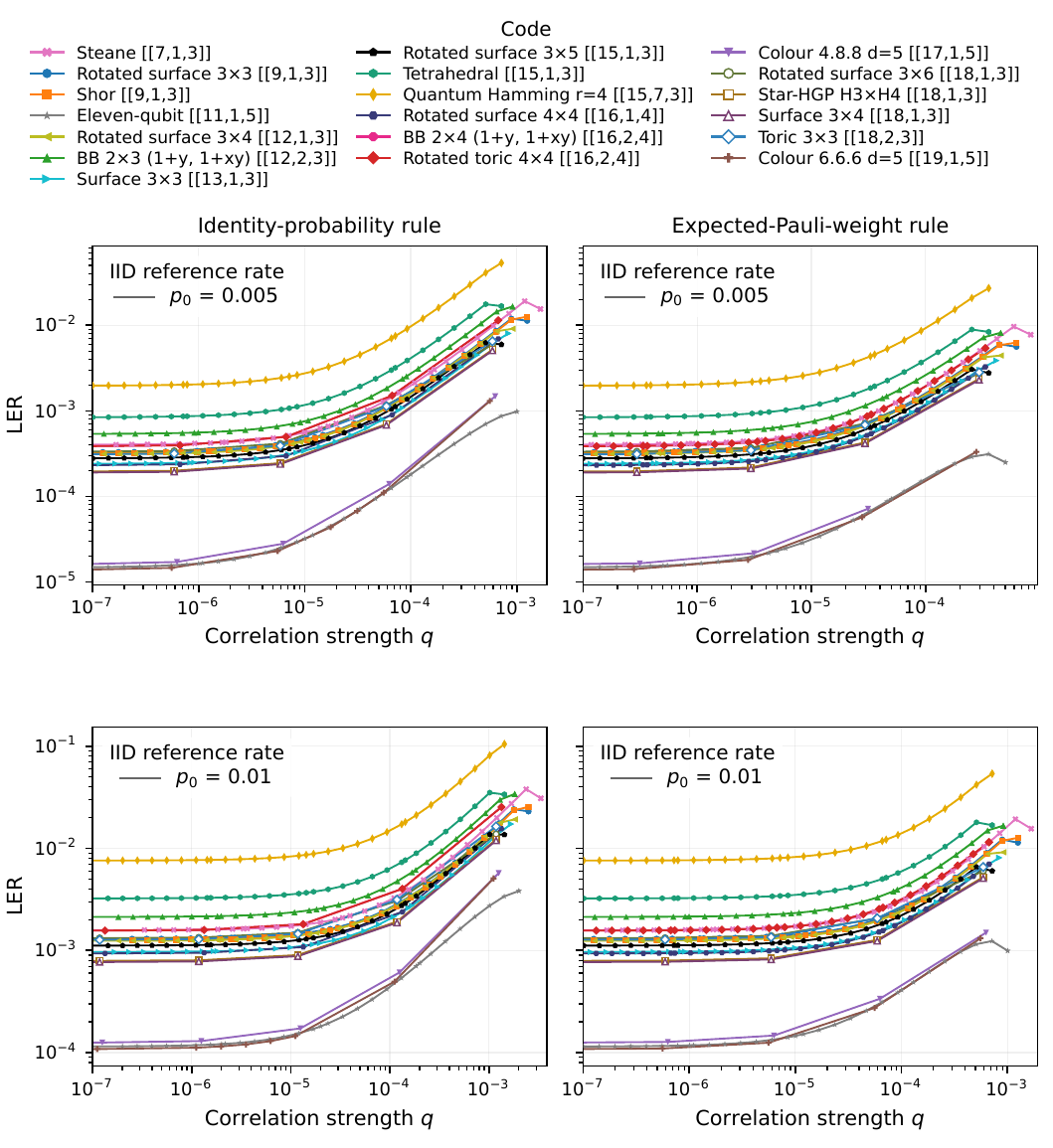}
  \caption{\textbf{Experiment 1 for the extended code set} under the identity-probability rule (left column) and the expected-Pauli-weight rule (right column), as in Fig.~\ref{fig:uniform_correlations_matching_rules}. The upper and lower rows use the IID reference rates \(p_0=5\times10^{-3}\) and \(p_0=10^{-2}\), respectively, and all panels share the legend. The horizontal axes give the correlation strength \(q\). In the right column, the \(4.8.8\) colour-code curve for \(p_0=5\times10^{-3}\) ends at \(q\approx3.1\times10^{-5}\), before its \(p=0\) endpoint at \(q\approx3.1\times10^{-4}\).}
  \label{fig:ext_uniform}
\end{figure}

\begin{figure}[tp]
  \centering
  \includegraphics[width=\textwidth,page=1]{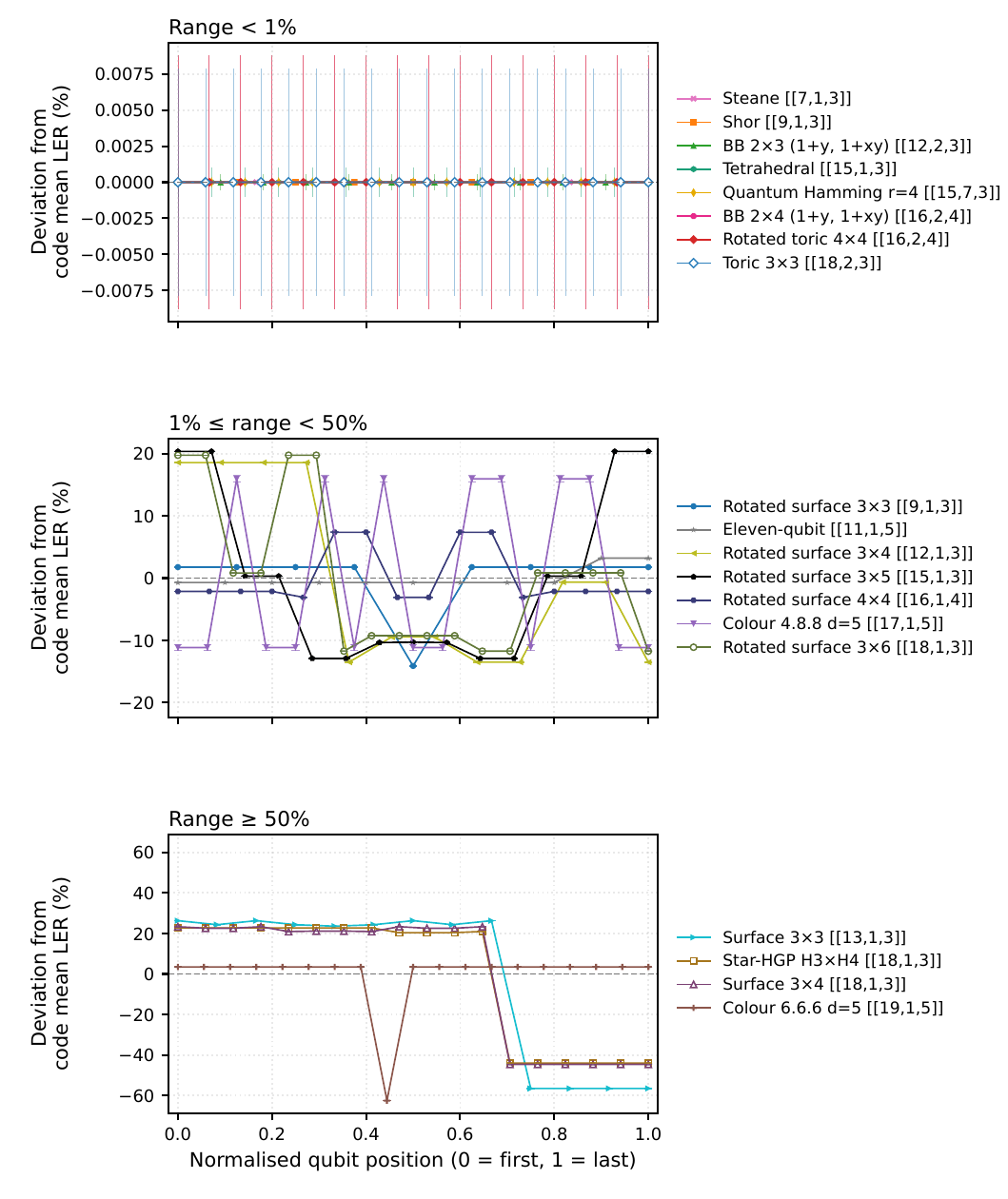}
  \caption{\textbf{Experiment 2 for the extended code set}, as in Fig.~\ref{fig:hot_qubit_location_ler_deviation}. Each point gives the relative deviation, in percent, of the LER at that elevated-noise-qubit location from the mean over all locations in the same code, with \(p=10^{-3}\) and \(h\approx2.1\times10^{-2}\). The panels group the codes by the range of this deviation over locations: below \(1\%\) (top), from \(1\%\) to \(50\%\) (middle), and at least \(50\%\) (bottom). The vertical bars give the interval that follows from the LER bounds of Appendix~\ref{app:ml-decoding}.}
  \label{fig:ext_deviation}
\end{figure}

\begin{figure}[tp]
  \centering
  \includegraphics[width=\textwidth,page=1]{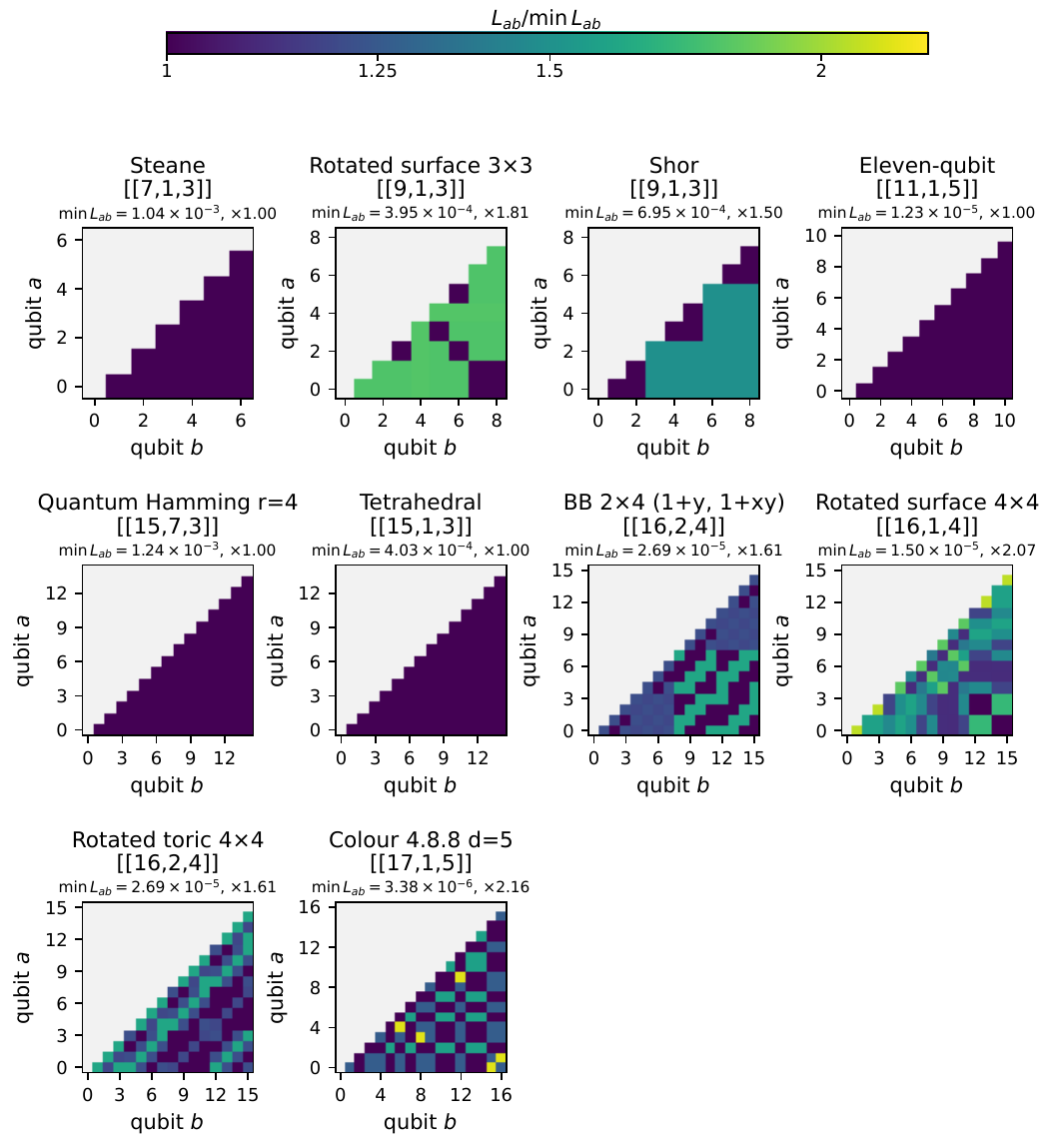}
  \caption{\textbf{Experiment 3 for the extended code set, low-variation codes.} Each cell gives the LER of one selected-pair location divided by the lowest LER in the same code, on a colour scale shared by all low-variation codes, which are the codes whose highest LER is less than a factor of \(10^{0.5}\) above their lowest. Each panel reports the lowest LER \(\min_{a<b}L_{ab}\) and the ratio \(\max_{a<b}L_{ab}/\min_{a<b}L_{ab}\). A uniform panel indicates that the LER of that code does not depend on the pair location.}
  \label{fig:ext_swing_1}
\end{figure}

\begin{figure}[tp]
  \centering
  \includegraphics[width=\textwidth,page=2]{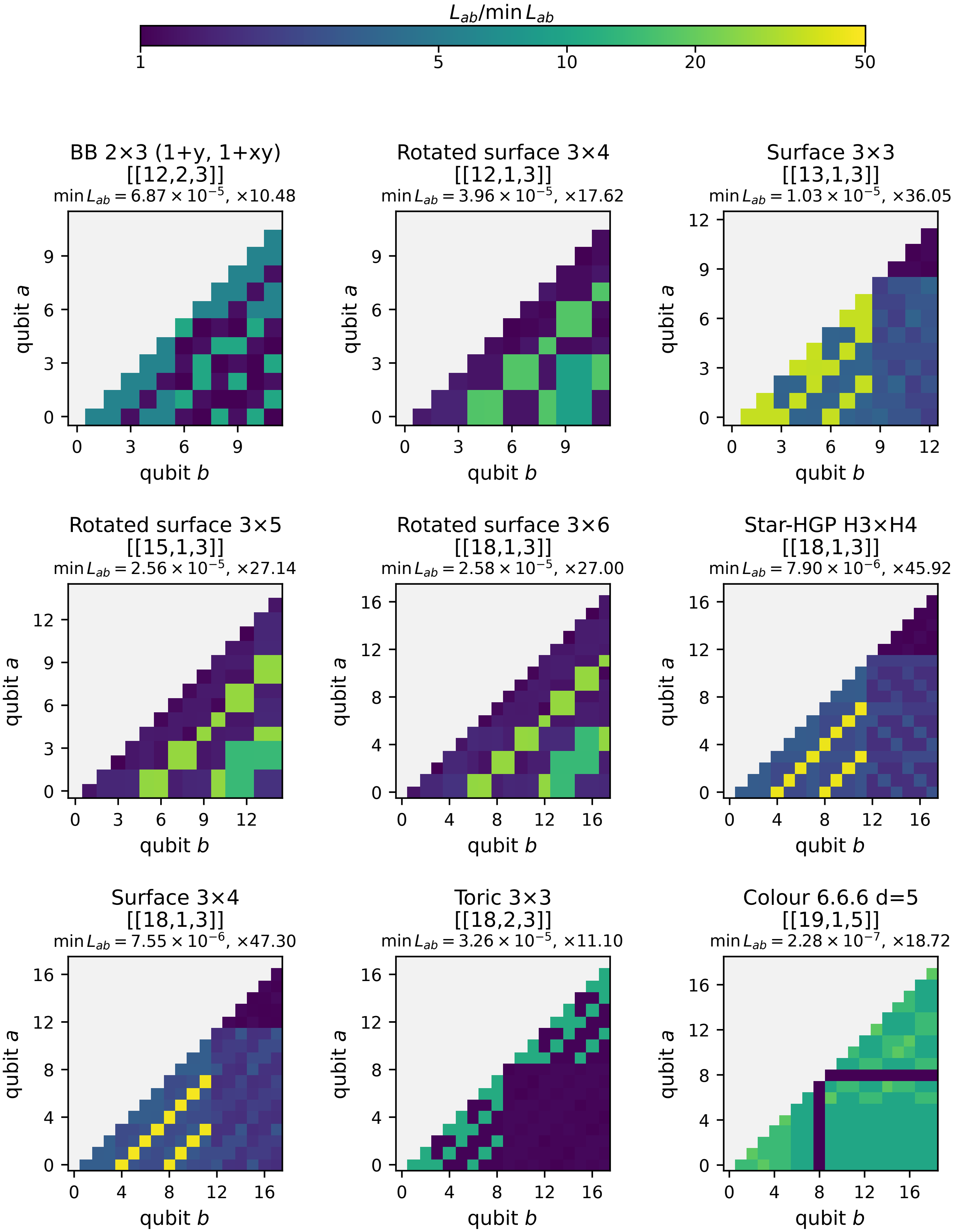}
  \caption{\textbf{Experiment 3 for the extended code set, high-variation codes}, with the quantities of Fig.~\ref{fig:ext_swing_1} on a colour scale shared by all high-variation codes.}
  \label{fig:ext_swing_2}
\end{figure}

\begin{figure}[tp]
  \centering
  \includegraphics[width=\textwidth,page=1]{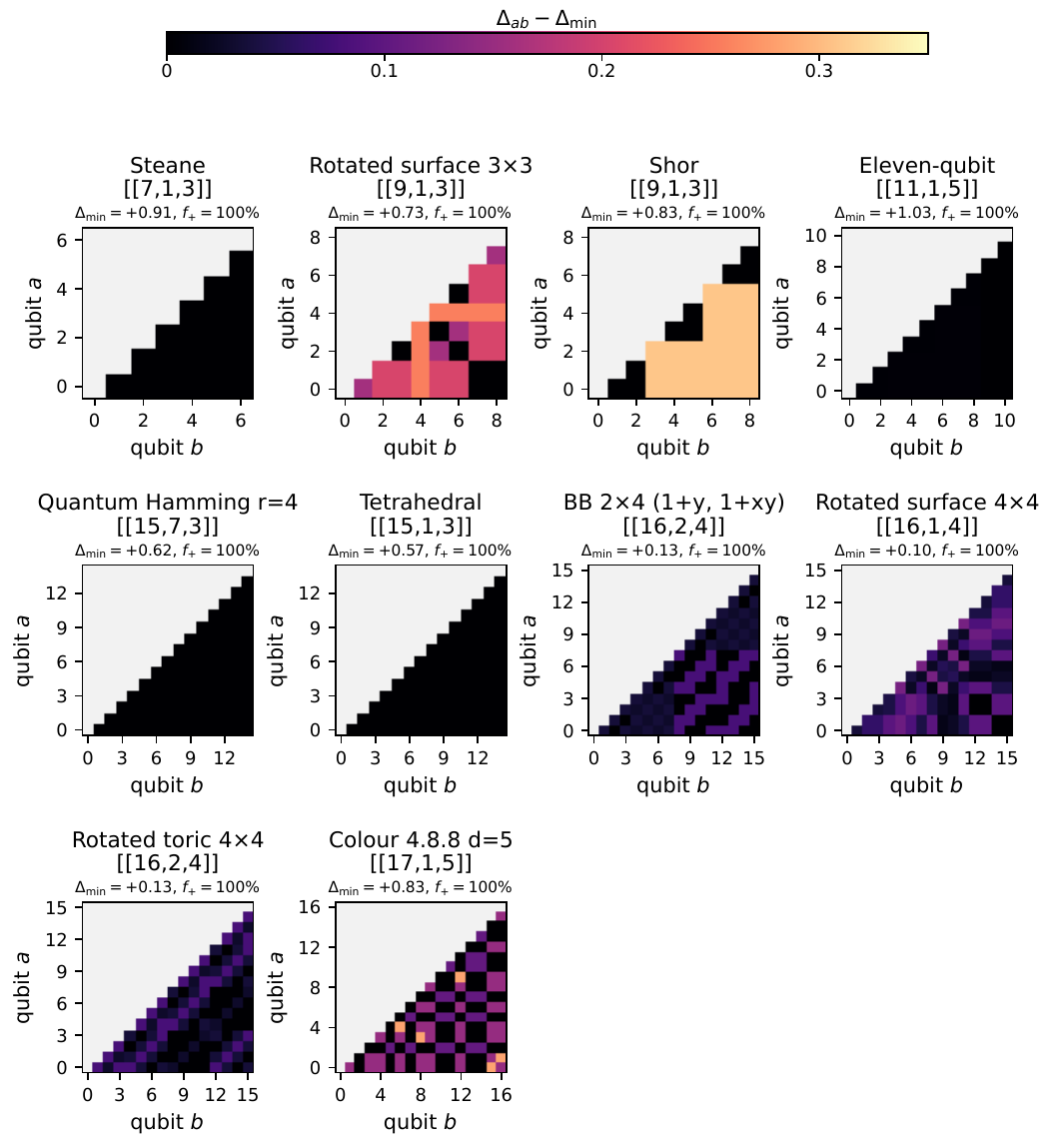}
  \caption{\textbf{Experiment 4 for the extended code set, low-variation codes.} Each cell gives \(\Delta_{ab}-\Delta_{\min}\) for one selected-pair location, where \(\Delta_{\min}\) is the lowest \(\Delta_{ab}\) in the same code, on a colour scale shared by the codes whose \(\Delta_{ab}\) varies by less than \(0.5\) over pair locations. This grouping differs from the grouping by LER ratio in Fig.~\ref{fig:ext_swing_1}. Each panel reports \(\Delta_{\min}\) and the fraction \(f_{+}\) of locations with \(\Delta_{ab}>0\). A uniform panel indicates that \(\Delta_{ab}\) does not depend on the pair location.}
  \label{fig:ext_logratio_swing_1}
\end{figure}

\begin{figure}[tp]
  \centering
  \includegraphics[width=\textwidth,page=2]{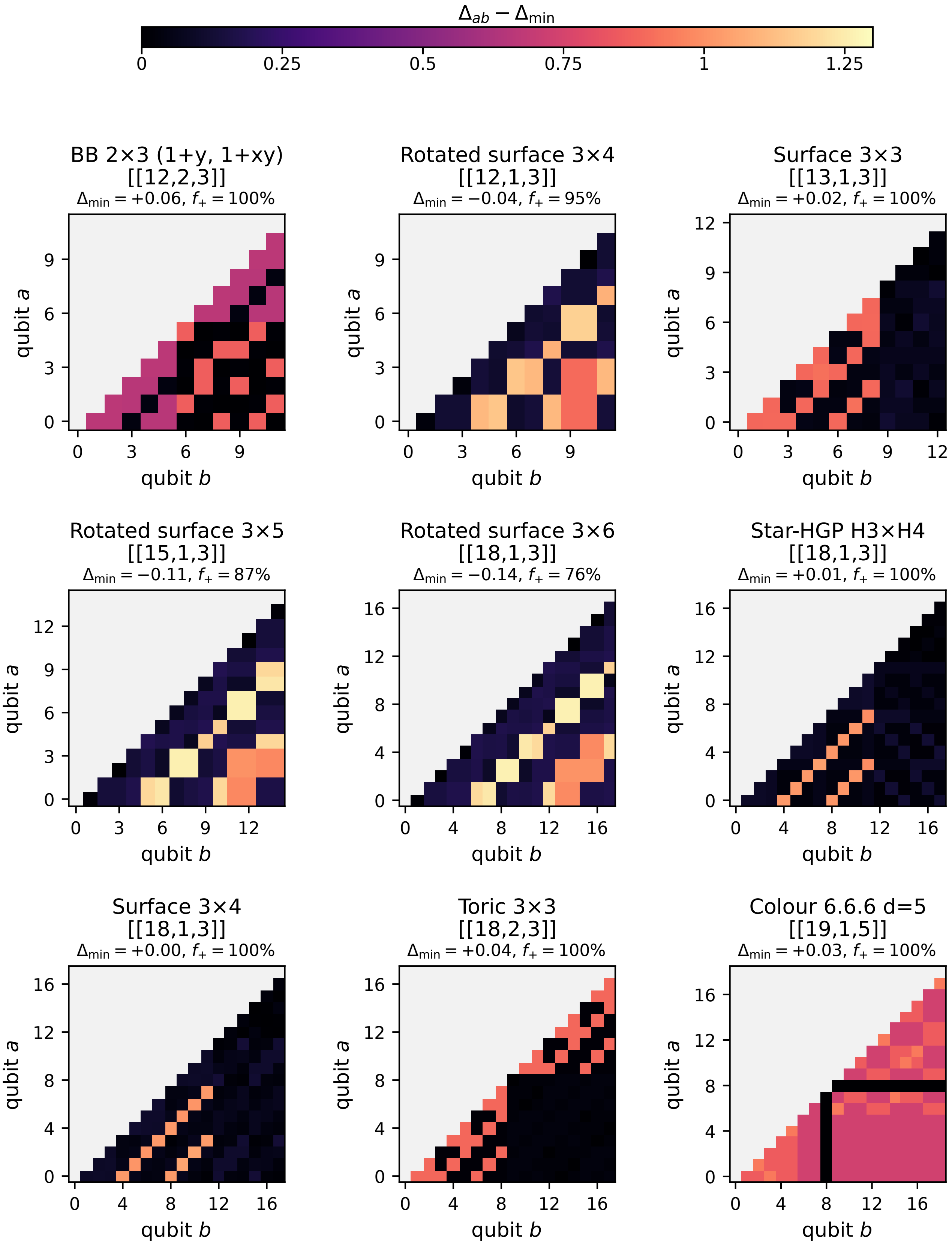}
  \caption{\textbf{Experiment 4 for the extended code set, high-variation codes}, with the quantities of Fig.~\ref{fig:ext_logratio_swing_1} on a colour scale shared by the remaining codes.}
  \label{fig:ext_logratio_swing_2}
\end{figure}

\begin{figure}[tp]
  \centering
  \includegraphics[width=\textwidth,page=1]{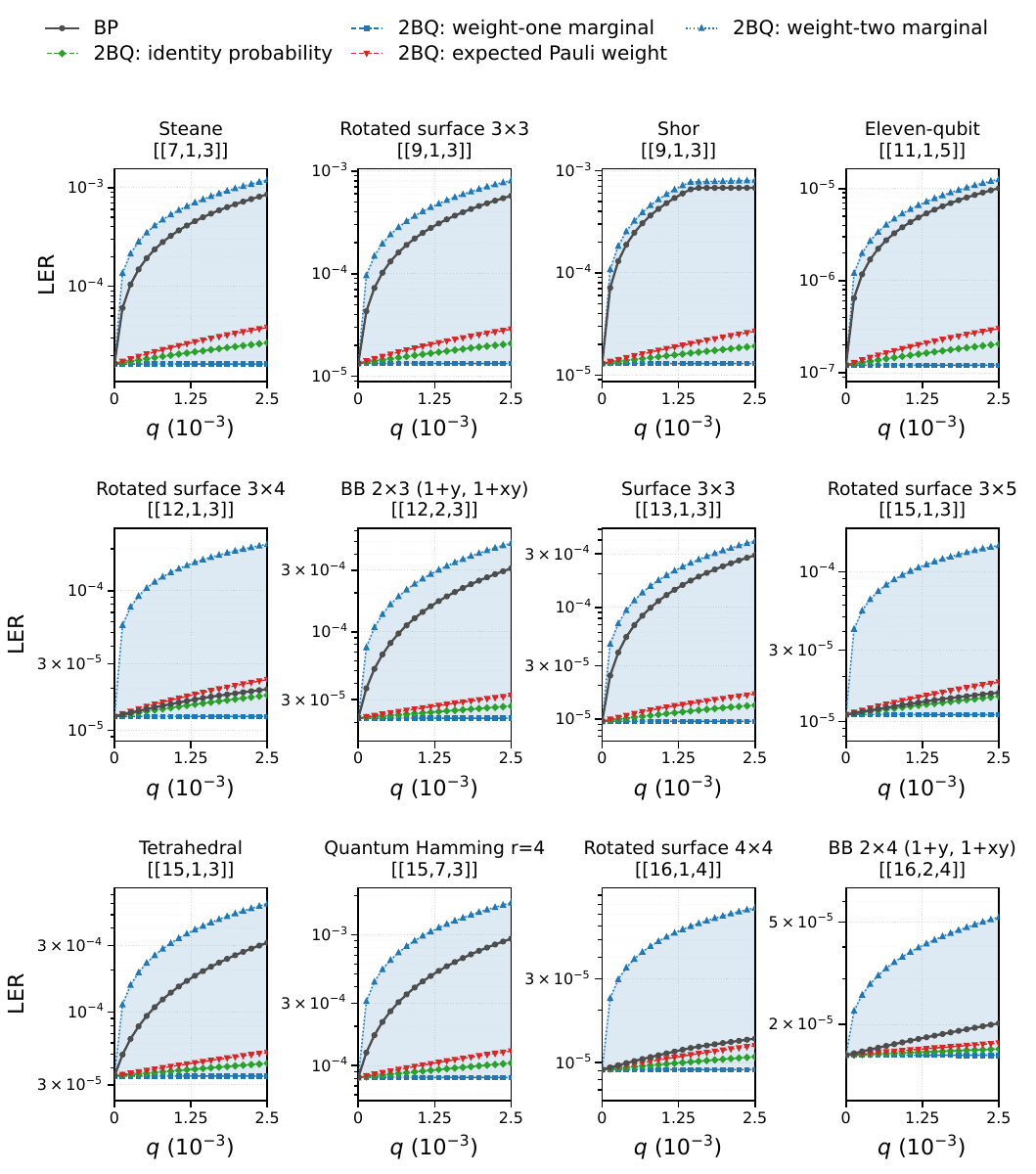}
  \caption{\textbf{Experiment 5 for the extended code set (part 1 of 2)}, as in Fig.~\ref{fig:hot_link_and_matched_two_hot_qubit_ler_curves}. Each panel shows the BP LER and the four matched 2BQ reference curves for the pair \((0,1)\) and \(p=10^{-3}\), with the same markers and shaded band.}
  \label{fig:ext_curves_1}
\end{figure}

\begin{figure}[tp]
  \centering
  \includegraphics[width=\textwidth,page=2]{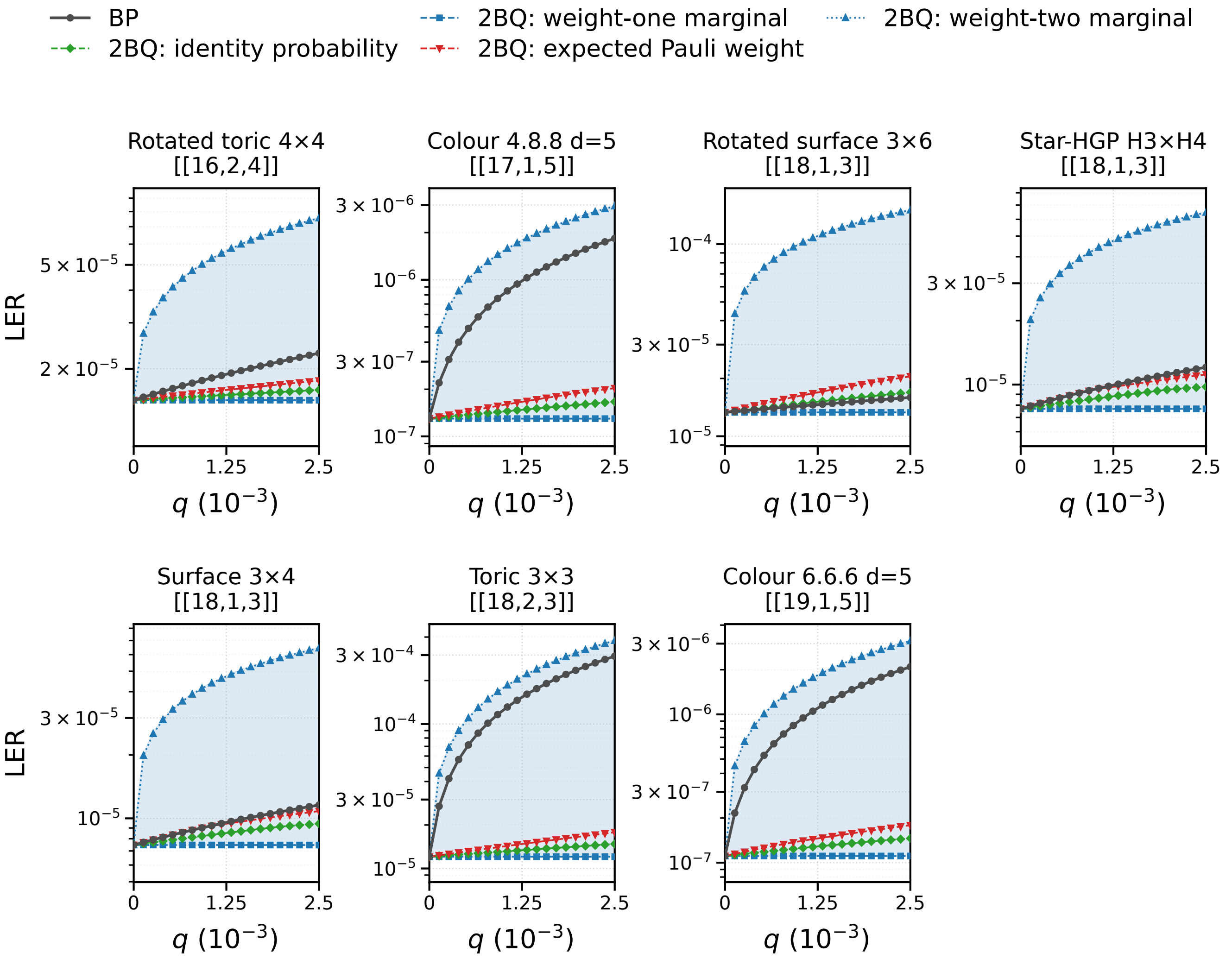}
  \caption{\textbf{Experiment 5 for the extended code set (part 2 of 2)}, as in Fig.~\ref{fig:hot_link_and_matched_two_hot_qubit_ler_curves}. Each panel shows the BP LER and the four matched 2BQ reference curves for the pair \((0,1)\) and \(p=10^{-3}\), with the same markers and shaded band.}
  \label{fig:ext_curves_2}
\end{figure}

\clearpage
\twocolumngrid
\bibliography{references}

\end{document}